# Spatiotemporal observation of quantum coherent energy transfer in a single donor-acceptor molecular pair

Caiyun Chen[1]†, Michele Pisarra[2,3]†, Giulio Cerullo[4,5], Klaus Kern[1], Fernando Martin[6,7,8]*, Manish Garg[1]*

[1]Max Planck Institute for Solid State Research, Heisenbergstr. 1, 70569 Stuttgart, Germany

[2]Dipartimento di Fisica, Università della Calabria, Via P. Bucci, cubo 30C, 87036, Rende (CS), Italy

[3]INFN-LNF, Gruppo Collegato di Cosenza, Via P. Bucci, cubo 31C, 87036, Rende (CS), Italy

[4]Dipartimento di Fisica, Politecnico di Milano, Milano, Italy

[5]Istituto di Fotonica e Nanotecnologie – Consiglio Nazionale delle Ricerche, Milano, Italy

[6]Instituto Madrileño de Estudios Avanzados en Nanociencia (IMDEA Nano), Faraday 9, Cantoblanco, 28049 Madrid, Spain

[7]Departamento de Química, Facultad de Ciencias, Módulo 13, Universidad Autónoma de Madrid, 28049 Madrid, Spain

[8]Instituto de Física de la Materia Condensada (IFIMAC), Universidad Autónoma de Madrid, 28049 Madrid, Spain

*Corresponding authors. Email: mgarg@fkf.mpg.de and fernando.martin@imdea.org

†These authors contributed equally to this work: C. Chen and M. Pisarra

# Abstract

**The quantum coherent mechanism of charge and energy transfer in photophysical processes in nature has been hotly debated; nonetheless, it is difficult to investigate and establish in lossy bulk phase molecular systems. Here, we demonstrate direct real space-time probing of intermolecular energy transfer between a single donor (platinum phthalocyanine, PtPc) and a single acceptor (zinc phthalocyanine, ZnPc) molecule, where the separations between the molecules were precisely controlled in a scanning tunneling microscope (STM). Long-lived quantum coherent oscillations between the excited states of the donor-acceptor molecules, lasting as much as ~800 fs, were measured with typical periods of ~70 fs. Underlying these oscillations were also the excitonic coherences (quantum beatings) of both molecules (~2 fs), corroborating the wavelike exciton-mediated energy transfer between them. Excitons launched by ultrashort laser pulses oscillate between the molecules, leading to coherent transfer of the electronic excitation energy between them. Reducing the intermolecular separation from ~2.1 nm to ~1.4 nm provided a knob for modulating the period of wavelike energy transfer from ~100 fs to ~70 fs. Direct experimental access to the phase of the energy transfer oscillations and the spectral amplitude of the involved electronic states enabled us to reconstruct the excitonic wavepacket motion between the molecules.**

# Introduction

During photosynthesis, light-harvesting complexes absorb solar photons and funnel the resulting electronic excitation energy to the reaction centre, where charge separation initiates the conversion of light energy into chemical energy[1,2]. Besides this incoherent funnelling process, an alternative energy transfer mechanism has been intensely debated in the last decades, whereby quantum coherence between the electronic states of the molecules enables a wavelike energy transfer[3-7], overcoming the energy barrier between the molecules. Long-lived oscillations reported in two-dimensional electronic spectroscopy experiments were initially interpreted as signatures of such electronic coherences[8]; however, it was later argued that they arose from intramolecular vibronic coupling, as environmental fluctuations in the ambient conditions cause rapid electronic dephasing[9-11]. Settling the long-standing scientific debate on the presence of such quantum coherences demands a direct spatiotemporal measurement of energy-transfer dynamics at the single-molecule level.

Leveraging the capability to perform single-molecule experiments in an ultrafast scanning tunnelling microscope[12-22] (STM), here we track the quantum coherent energy transfer between a single donor and a single acceptor molecule in real space and time. A combination of different metal-centre-based phthalocyanine molecules has been used in the past for real-space, steady-state spectroscopic investigation of the incoherent resonance energy transfer[23-25] (RET) and of the crossover from the incoherent RET to the coherent energy transfer regime under strong electronic coupling between the molecules[26]. Nevertheless, such steady-state experiments did not provide explicit temporal information on the dynamics of the process.

In this work, we use an ultrashort pulse to locally photoexcite excitons in the higher optical gap PtPc molecule (~1951 meV), hereafter referred to as the donor molecule. We then observe coherent energy transfer to an adjacent ZnPc molecule with a lower optical gap (~1905 meV), hereafter referred to as the acceptor molecule. The intermolecular separations between the two molecules were precisely controlled in the experiments. To investigate energy transfer dynamics between the molecules we use excitonic wavepacket interferometry[27-32] performed by a sequence of two delay-controlled broadband laser pulses (pulse duration: $\tau_{\text{pulse}}$ ~10 fs). We observe long-lived coherent oscillations with a period of ~70 fs, consistent with the beat period expected from the energy separation between the donor and acceptor excitonic resonances. These oscillations provide evidence for wavelike energy transfer between the excited states of the donor and acceptor molecules. Underlying this quantum coherence were also the excitonic coherences of the individual molecules, implying a wavelike oscillation of the excitons during the coherent energy transfer. Reducing the intermolecular separation from ~2.1 nm to ~1.4 nm strengthens the intermolecular coupling and shortens the period of the energy-transfer oscillations from ~100 fs to ~70 fs. The electronic states of the individual molecules experience an energy shift with decreasing intermolecular separation and, at smaller separations (~1.42 nm), new delocalized electronic states emerge due to the stronger electronic coupling between the molecules. Here, the distinguishability between the donor and acceptor molecules is lost. The decoherence time of the energy transfer oscillations in strongly coupled molecules was found to be significantly longer (~830 fs) compared to the weakly interacting molecules (~300 fs), indicating an efficient band-like energy transfer in such molecular systems[33]. The measured phase of the coherent exciton and energy oscillations and the relative spectral amplitudes of the involved levels enabled a reconstruction of the excitonic wavepacket motion between the two molecules.

## Results

### Orbital-resolved excitonic wavepacket interferometry in single molecules

In our experiments, ultrashort laser pulses ($\tau_{\text{pulse}}$ ~10 fs) illuminate single PtPc and ZnPc molecules present in the plasmonic tunnel junction of an STM formed by a Ag nanotip and a Ag(111) substrate, as schematically displayed in Fig. 1a (see also Fig. S1 in SM). The atomic structures of the molecules are shown in Fig. 1b. The mechanism of quantum coherent energy transfer is schematically illustrated in Fig. 1c. Owing to the proximity between the donor-acceptor molecules, the excitonic states in the individual molecules get coupled, thus, enabling a wavelike electronic energy transfer between the molecules. This is in contrast with incoherent RET resulting from remote energy transfer between the molecules via dipole-dipole interactions.

An ultrathin insulating film of NaCl (3 monolayers thick) underneath the molecules prevents the quenching of electron dynamics by the underlying metallic substrate. The bandwidth of the exciting laser pulses is broad enough[34] (~1800−2100 meV) to simultaneously excite several electronic states in both molecules. The strong plasmonic confinement of the optical near fields at the apex of the STM nanotip over the molecules enables sub-Angstrom local photoexcitation of one of the two molecules[35-38], as sketched in Fig. 1a. On interaction with a sequence of time-delayed ($\tau$) resonant laser pulses, hereafter referred to as ‘pulse-1’ and ‘pulse-2’, a coherent superposition of the excitonic wavefunctions is generated in the molecules[27,30,32,35,39]; $\Psi(t,\tau) = \varphi_1(t) + \varphi_2(t - \tau)$, where $\varphi_1$ and $\varphi_2$ are excitonic wavefunctions launched by the individual pulses. The quantum interference of the wavepackets modulates the laser-induced photocurrent ($I$) in the STM junction sinusoidally with a frequency that is directly linked to the optical gaps ($\Delta E$) in the molecules. The modulation undergoes an exponential decay, which provides the measure of the decoherence time ($T_2$) of the excited states; $I(\tau) \propto \cos(\frac{\Delta E}{\hbar}\tau)\exp(-\frac{\tau}{T_2})$.

We first apply wavepacket interferometry to the individual molecules. Figures 1d and 1e show the temporal evolution of the photocurrent measured as a function of the delay between pulse-1 and pulse-2 with the Ag nanotip positioned over the PtPc or ZnPc molecules, respectively. Bottom-right insets in Fig. 1d and Fig. 1e show the constant current STM topographic images of the molecules. When the tip is over the PtPc molecule, ultrafast oscillations in the photocurrent with a period of ~2.12 fs (bottom-left inset of Fig. 1d) persevere for more than ~1.2 ps, yielding a decoherence time of ~790 fs (Fig. S2 in SM). Whereas when the tip is placed over ZnPc, the ultrafast oscillations in the photocurrent have a period of ~2.17 fs and fade after ~500 fs, revealing a shorter $T_2$ time of ~350 fs (Fig. S2 in SM). A comparison of the spectra obtained by fast Fourier transformation (FFT) of the time-resolved traces in Fig. 1d and Fig. 1e with the spectra measured by STM induced electroluminescence[40,41] (STML) is shown in Fig. 1g and Fig. 1h, respectively. An apparent spectral overlap between the STML (red curves) and FFT spectra (blue curves) can be seen, showing that wavepacket interferometry captures the exciton dynamics in the two molecules. It is worth mentioning that the spectral linewidths of the recorded STML spectra are significantly broader than those of the FFT spectra, primarily due to the fact that luminescence integrates over incoherent relaxation and multiple radiative pathways, whereas the wavepacket interferometric photocurrent selectively detects the phase-coherent optical response[42]. Time-resolved measurement on the bare three-monolayer NaCl film exhibits oscillations in the photocurrent that do not persist beyond ~20 fs (Fig. 1f). Figure 1i shows the comparison of the FFT spectrum retrieved from the time-resolved trace in Fig. 1f with the far-field spectrum of the laser pulses. The laser pulses undergo plasmonic reshaping in the near-field of the STM junction and broaden temporally to ~20 fs. Figures S3 and S4 in the SM present the complete characterization of the molecules with the laser pulses as well as the femtosecond photocurrent imaging of different orbitals of the molecules. The details of the methodology of time-resolved photocurrent measurements on single molecules can be found in an earlier work[35].

## Quantum coherent wavelike energy transfer

We now move on to track energy transfer dynamics between PtPc and ZnPc molecules. A series of topographic STM images of artificially created donor-acceptor molecular architectures of PtPc-ZnPc is shown in the left-panels of Fig. 2a-2c. The right-panels in Fig. 2a-2c depict the corresponding molecular geometries. The intermolecular separation ($d$) between the molecules as annotated in each figure was estimated from the distance between the metal centres in the two molecules. Figures 2d-2f show the time-resolved photocurrent measurements with the nanotip positioned over the PtPc molecules as indicated by the red dots in Fig. 2a-2c, respectively. By placing the nanotip over the PtPc molecule ensures local photoexcitation of only the donor molecule and tracking of the subsequent energy transfer dynamics away from the acceptor ZnPc molecule. At a relatively larger intermolecular separation of ~2.2 nm, the time-resolved measurement shown in Fig. 2d simply captures the exciton dynamics akin to an isolated PtPc molecule (Fig. 1d), as also confirmed by the corresponding FFT spectrum shown in Fig. 2g. However, at a shorter intermolecular distance of ~1.69 nm (Fig. 2e), the exciton dynamics measured over the PtPc molecule (red dot in Fig. 2b) becomes complex and underlies excitonic spectral features in both the PtPc and ZnPc molecules as revealed by the FFT spectrum of the time trace in Fig. 2h. On further reducing the intermolecular separation to ~1.56 nm (Fig. 2f), the excitonic peak corresponding to the ZnPc molecule exhibits a notable redshift in its energy (Fig. 2i).

The observation of excitonic dynamics in both the ZnPc and PtPc molecules, while the nanotip is positioned over the PtPc molecules during the measurements, indicates that energy transfer dynamics is unfolding between the molecules (Fig. 1c). Three distinct oscillations arising from different quantum coherence channels underlie the time-resolved photocurrent measurements shown in Fig. 2e and Fig. 2f. The first two oscillations are due to the interference of the excitonic wavepackets in single PtPc and ZnPc molecules, associated with excitation energies of 1951 and 1905 meV, respectively (Fig. 2h and Fig. 2i), hence to ultrafast oscillations with periods of ~2.12 and ~2.17 fs, respectively. The third quantum-coherence channel exhibits a much longer oscillation period of ~80 fs, forming the red envelope of the slower oscillations in Fig. 2e and Fig. 2f. Its persistence beyond 600 fs indicates a long-lived phase relationship between the excitonic states of PtPc and ZnPc molecules. This oscillation (quantum beat) period agrees with the ~50 meV energy separation between the two excitonic states ($\Delta E$), for which $T_{\text{beat}} = h/\Delta E \approx 80$ fs. Figures S6 and S7 in SM show the variation of the recorded quantum coherences with the nanotip of the STM placed at multiple locations over the molecules for intermolecular separation of ~1.56 nm and ~1.72 nm, respectively. Measurements with the nanotip of the STM placed over the ZnPc molecule revealed only the excitonic coherence of the ZnPc molecule and no coherent energy transfer was observed.

It is worth mentioning that the incoherent RET also unfolds between the molecules upon photoexcitation with the laser pulses; however, the wavepacket interferometric measurements are insensitive to it. Incoherent RET cannot maintain a long-lived phase relationship between the involved excitonic states.

Figures 2j ($d$ = 1.6 nm) and 2k ($d$ = 2.2 nm) show the temporal evolution of the local response of the PtPc-ZnPc complex obtained from a solution of the time-dependent Schrödinger equation (TDSE) with electronic energies and transition dipole moments provided by time-dependent density functional theory (TDDFT). The effect of the local excitation and detection of laser-induced tunnelling current by the STM nanotip was considered by computing the time-dependent laser-induced transition density variation (see SM for more details) and integrating this quantity in a limited portion of space near the tip apex (dashed red-circles in the insets of Fig. 2j and 2k depict the local area of integration, with the centre of the circles being the location of the nanotip as in the experiment). For an intermolecular distance of $d$ = 1.6 nm, quantum oscillations arising from the phase difference between the excitonic states of the individual molecules can be clearly seen (Fig. 2j), whereas they are vanishingly small for the case of $d$ = 2.2 nm (Fig. 2k). As in the experiment, the corresponding FFT spectra shown in Fig. 2l exhibit excitonic peaks in both molecules for the smaller intermolecular distance $d$ = 1.6 nm, while only the excitonic state of PtPc is discernible for $d$ = 2.2 nm (Fig. 2g and Fig. 2i). The calculations also predict a small redshift of the excitonic peak in the ZnPc molecule for the shorter distance (Fig. 2i). Even though the TDDFT simulations qualitatively agree with the experiments, quantitative discrepancies in the transition energies remain, reflecting a well-known limitation of DFT and TDDFT methods in accurately predicting excitation energies[43].

In order to ascertain that the quantum coherence between the excited electronic states of the PtPc and ZnPc molecules indeed accounts for the observed energy transfer dynamics, we measured how the slow photocurrent oscillations depend on the intermolecular separation. Figure 3a shows a series of quantum coherences for the slower oscillations in the time-resolved measurements, similar to the red curves in Fig. 2e and 2f, when the intermolecular separation was varied from ~1.42 nm to ~2.08 nm. Figure S5 in the SM shows the corresponding topographic STM images of the molecules and position of the nanotip over the PtPc molecule during the measurements. The gradual change of the oscillation period of this quantum coherence as a function of the increasing intermolecular distance is shown in Fig. 3b. As can be seen, the oscillation period increases gradually from ~70 to ~100 fs. Such an increase of the period with intermolecular separation is qualitatively captured from the energy splitting of the excited states calculated by TDDFT (inset of Fig. 3b). Figure 3c shows the FFT spectra retrieved from the time-resolved photocurrent measurements with varying intermolecular distance. Tilted blue dashed lines in Fig. 3c denote the shift in the energies of the excitons of the two molecules when their intermolecular distance was gradually decreased. Down to an intermolecular separation of ~1.56 nm, the exciton of the ZnPc molecule exhibits a gradual red energy shift, whereas the exciton of the PtPc molecule displays a blue energy shift. This shift in the exciton energies of the two molecules is the result of the interaction between the ZnPc and PtPc molecules, whose strength scales asymptotically with the inverse of the sixth power of the intermolecular distance (van der Waals interaction). At small intermolecular distances (<1.6 nm), stronger orbital interaction between the molecules is expected[26,40,44], which likely leads to the abrupt change in the variation of the energies of the excitons at the intermolecular distance of ~1.42 nm in Fig. 3c. Similar spectral shifts in the exciton energy of the ZnPc molecule undergoing RET with a neighbouring PtPc molecule have been recently shown in steady-state measurements[45].

The optical spectra of the PtPc-ZnPc complexes simulated by TDDFT capture the observed behaviour of the gradual shift of their exciton energies with decreasing intermolecular distance. TDDFT also predicts the emergence of new peaks at the intermolecular distance of ~1.42 nm (top curve in Fig. 3d), where the stronger intermolecular interaction lifts the degeneracy of the exciton states in each molecule. By describing the local electric field below the apex of the nanotip with two point-dipoles and considering the local transition dipole matrix elements, an even richer scenario emerges, where the optical activity of some excited states is enhanced or supressed, depending on the tip position, influencing the intensity of the corresponding peak (Fig. S15 in SM). This fact reasonably reproduces the atomic-scale variation of the measured excitonic spectra.

At intermolecular separations larger than ~2.1 nm, no energy transfer between the molecules was measured (Fig. 3c). The efficiency of energy transfer between the molecules increases dramatically with decreasing intermolecular distance, as apparent by the increasing spectral amplitude of the exciton of the acceptor ZnPc molecule, and correspondingly the decreasing spectral amplitude of the exciton of the donor PtPc molecule (Fig. 3c). For intermolecular separations > 1.56 nm, the coherent energy transfer could only be excited from the PtPc molecule (Figures S6 and S7 in SM), which has a higher exciton energy; nevertheless, once set in motion, the energy and excitons could oscillate between the molecules.

## Coherent energy transfer dynamics in strongly coupled molecules

Figure 4a shows the topographic STM image of the PtPc-ZnPc complex for the intermolecular distance of ~1.42 nm. Time-resolved photocurrent measurements with the nanotip placed on top of the PtPc molecule (Fig. 4b and Fig. 4c) exhibit exciton dynamics across a multitude of states as revealed by the FFT spectra shown in Fig. 4h. The coloured vertical bands denote the spectral positions of the new (delocalized) and the native (localized) excitonic states. The dominant exciton energies at this position of the nanotip are both red-shifted with respect to the native excitons of the isolated molecules. A relatively weaker exciton peak of the PtPc can also be seen. The delocalized excitonic states are referred to as $E_{dimer}$ and $E'_{dimer}$. A slight variation in the position of the nanotip during the measurement manifests as modulation of the relative intensities of the excitons. This attests to the atomic-scale variation of the local transition dipole moments facilitated by the strong localization (Å-scale) of the electric field of the laser pulses beneath the nano tip apex.

The time traces in Fig. 4b and 4c encompass quantum coherences of the red-shifted excitons ($E_{dimer}$) of the molecules as well as their coherences (beatings) with the native excitons of the molecules. In contrast to the larger intermolecular separation cases (Fig. 3a), a much slower oscillation evolving in the envelope (red curve in Fig. 4c) of the time-resolved measurement appears, as indicated by the vertical green arrows. The origin of this slow oscillation (~700 fs) in the quantum coherence is the beating between the newly emerged exciton ($E'_{dimer}$) and the native exciton of the PtPc molecule, which are separated by ~6 meV (see also Fig. S16 in SM). The schematic depiction of all the plausible channels of quantum coherence in this case is shown in Fig. 4g.

The measured coherent energy (exciton) oscillations for molecules with intermolecular separations greater than ~1.56 nm decay with a decoherence time of ~350 fs (Fig. 3a and Fig. S8 in SM), which is linked to the decoherence time of the exciton in the isolated ZnPc molecule (Fig. 1e and Fig. S2 in SM). Strikingly, for the strongly interacting molecules (~1.42 nm), coherent oscillations exhibit a significantly longer decoherence time of ~830 fs (Fig. 4b and Fig. S8 in SM). This can be ascribed to the formation of delocalized excitonic states in the two molecules. Efficient band-like (delocalized) exciton transport over distances > 10 nm has been known in molecular aggregates with strong intermolecular coupling[33].

The delocalized nature of the energy and exciton transfer between the molecules can be seen from the measurements shown in Fig. 4d and Fig. 4e. Here, time-resolved photocurrent measurements albeit with the nanotip of the STM placed over the lower optical-gap ZnPc molecule exhibit long-lived quantum coherences similar to those excited and measured over the higher optical-gap PtPc molecule (Fig. 2e and Fig. 2f). Under strong electronic coupling, distinguishability between the donor and acceptor nature of the molecules is lost. The magnitude of the photocurrent arising from the ZnPc molecule is lower than that from the PtPc molecule, due to the different distribution of the local density of states, thus, affecting the signal-to-noise levels in the time traces (Fig. S3 and Fig. S4 in SM). Nonetheless, the FFT spectra retrieved from the measurements at positions ‘#3’ and ‘#4’ over the ZnPc molecule in Fig. 4d and Fig. 4e respectively, distinctly reveal the dominant contribution of the blue-shifted ($E'_{dimer}$) and the native exciton of the PtPc molecule. The atomic-scale spatial inhomogeneity of the excitonic states in the strongly coupled molecules can be seen from the measurement in Fig. 4f, at the nanotip position ‘#5’, where only the excitonic coherence corresponding to the red-shifted exciton in ZnPc ($E_{dimer}$) was measured.

## Reconstruction of the excitonic wavepacket motion

The time-dependent excitonic wavepacket launched by the pump pulse, which eventually leads to the wavelike coherent energy and exciton oscillations between the donor PtPc and the acceptor ZnPc molecules can be expressed as[46]:

$$|\Psi(t)\rangle \propto e^{-\Gamma_{PtPc}t}|\Psi_{PtPc}\rangle + \alpha e^{-\Gamma_{ZnPc}t}e^{i\varphi(t)}|\Psi_{ZnPc}\rangle,$$

where $|\Psi_{PtPc}\rangle$ and $|\Psi_{ZnPc}\rangle$ are the stationary excited state wavefunctions of the PtPc and ZnPc molecules, respectively. $\alpha$ denotes the spectral weight of the individual wavefunctions in the wavepacket and $\varphi(t)$ is the time-dependent phase of the evolving wavepacket. $\Gamma_{\mathrm{PtPc}}$ and $\Gamma_{\mathrm{ZnPc}}$ represent the decoherence rates of the excitonic wavefunctions in the PtPc and ZnPc molecules, which are ~ $(790 \text{ fs})^{-1}$ and ~ $(350 \text{ fs})^{-1}$, respectively (Fig. 1d and Fig. 1e). Steady-state spectroscopy provides an indirect access into the decoherence times of the excitons ($\Gamma = \hbar/T_2$), measurable from the spectroscopic linewidths, and the spectral weight $\alpha$, where $\alpha = \sqrt{(I_{\text{PtPc}}/I_{\text{ZnPc}})}$ is the ratio of the spectral amplitudes of the PtPc and ZnPc excitonic peaks. However, they fail to capture the time-dependent phase, $\varphi(t)$, which is the key to reconstructing the motion of the wavepacket[47,48]. In our experiments, the measured quantum coherence between the excitonic states of the PtPc and ZnPc molecules provides a direct access to this time-dependent phase[47], $\varphi(\tau) = \tau\Delta E_{beat}/\hbar$, where $\Delta E_{beat}$ is the energy difference between the excitonic states of PtPc and ZnPc molecules (Fig. 3c) and $\tau$ is the delay between the pulses. The wavepacket interferometric measurements are sensitive to the phase evolution of the wavepacket, in close analogy to the attosecond quantum beating experiments.

The duration of the exciting laser pulses (~10 fs) is significantly shorter than the oscillation period of the measured quantum coherences (~80 fs), resulting in an uncertainty better than ~$\pi/4$ in the determination of the phase of the wavepacket at the moment of excitation. State-of-the-art TDDFT simulations capture the spatial distribution of the steady state excited wavefunctions of complex molecules reasonably well, thus, completing all the ingredients required for reconstructing the excitonic wavepacket. The measured quantum coherent oscillations for the case of $d$ = 1.56 nm is shown in Fig. 5a along with its sinusoidal fitting (red-curve). The retrieved phase of the oscillations ($\varphi(\tau)$) is shown in Fig. 5b, which increases linearly with a slope of ≈0.083 rad/fs. Figure 5c shows the snapshots of the reconstructed excitonic wavepacket motion. A coherent out-of-phase oscillation of the excitonic wavepacket between the PtPc and ZnPc molecules can be markedly seen. The wavepacket flips its direction of motion every half-period of the coherent energy (exciton) oscillations and vanishes completely when the phase is a half-integral multiple of $\pi$, i.e., at 260 fs and 300 fs. The wavepacket motion reconstructed with the time-dependent phase ($\varphi(\tau)$) extracted from the TDSE simulations (Fig. S17 in SM) is in reasonable agreement with the experimentally reconstructed snapshots (Fig. 5c).

## Concluding Remarks

The above measurements attest to the wavelike quantum coherent nature of the energy transfer between the two molecules, which is mediated by excitons of both the donor PtPc and the acceptor ZnPc molecules. The established quantum coherence between the molecules indicates that both the energy as well as the excitons oscillate between the two molecules. The robustness of this conclusion stems from the wavepacket interferometric approach employed in the present work, which inherently suppresses contributions from incoherent electron population dynamics that typically dominate the measured response in more conventional pump–probe experiments[49,50], in combination with STM, which enable local excitation of one of the molecules at a very precise site.

The spatiotemporal visualization of quantum coherent energy and exciton transfer dynamics between prototypical donor and acceptor molecules as demonstrated in the current work opens the prospects for atomic-scale investigation of such phenomena in complex molecular systems, e.g., in a single light-harvesting complex. An extension of the present methodology to the two-dimensional spectroscopic investigation will help unravel the role of vibronic coupling and better resolve electronic coupling between the molecules in the energy transfer processes[51]. Conclusions deduced from the single molecule studies may help design efficient artificial light harvesting complexes, for instance, the optimal intermolecular distance between the donor and acceptor units, where excitons and energy can be efficiently transported over large distances without dissipation.

**Acknowledgments:** We thank Wolfgang Stiepany and Marko Memmler for technical support. C.C. acknowledges support from the Alexander von Humboldt. FM acknowledges the Ministerio de Ciencia, Innovación y Universidades projects PID2025-168755NB-C21 and PID2025-168755NB-C22, the "Severo Ochoa" Programme for Centres of Excellence in R&D (CEX2025-001660-S), and the "María de Maeztu" Programme for Units of Excellence in R&D (CEX2018-000805CEX2023-001316-M)) funded by MICIU/AEI/10.13039/501100011033. All calculations were performed at the Mare Nostrum Supercomputer of the Red Española de Supercomputación (BSC-RES), the Centro de Computación Científica de la Universidad Autónoma de Madrid (CCC-UAM), and the ‘Newton’ and ‘Alarico’ HPC machines of the Physics Department at Università della Calabria.

**Author contributions**: C.C. and M.P. contributed equally to this work. C.C., G.C, K.K., and M.G. built the experimental setup, performed the experiments and analyzed the experimental data. M.P. and F.M. designed and performed the theoretical calculations and analyzed the theoretical data. M.G. conceived the project and designed the experiments. All authors interpreted the results and contributed to the preparation of the manuscript.

**Competing interests:** The authors declare no competing interests.

**Data and materials availability:** The data supporting the findings of this study are provided in the main-text or the supplementary materials.

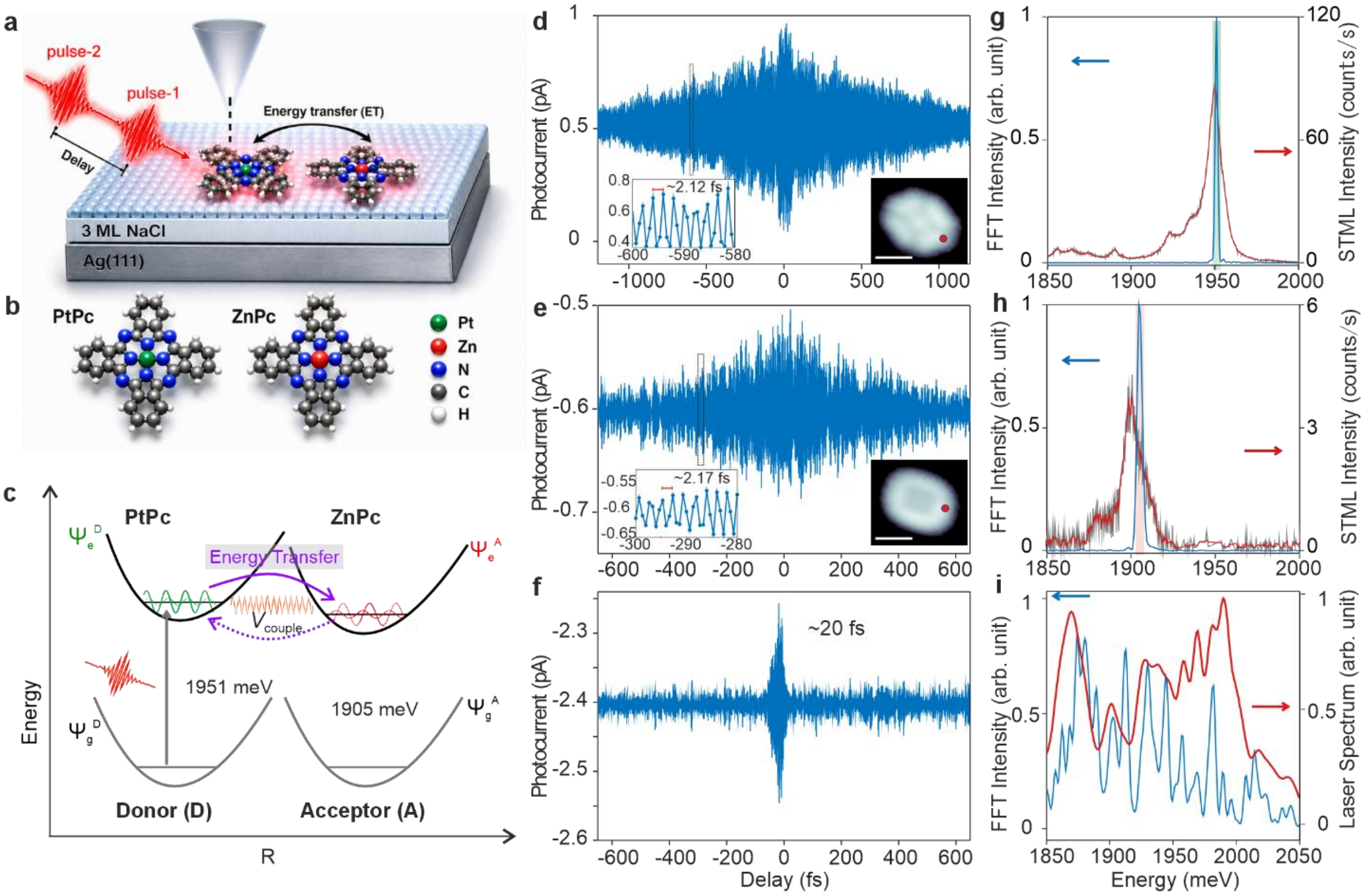

**Figure 1 | Atomic-scale tracking of electronic energy transfer between single donor-acceptor molecular systems. a,** Schematic illustration of local (atomic-scale) photoexcitation of a donor molecule by a pair of time-delayed ultrashort laser pulses (pulse-1 and pulse-2) resulting in coherent energy transfer to the adjacent acceptor molecule. Higher optical gap PtPc molecule (~ 1951 meV) acts as a donor molecule, whereas the lower optical gap ZnPc molecule (~ 1905 meV) acts as an acceptor molecule. PtPc and ZnPc molecules were deposited on thin insulating film of three monolayers thickness of NaCl over the Ag(111) surface. **b,** Molecular structure of PtPc and ZnPc molecules. **c,** Illustrative representation of the wavelike oscillatory energy transfer between the closely spaced molecules. Upon resonant photoexcitation of the donor molecule, photoexcitation energy as well as the excitons oscillate between the molecules. $\Psi_{g(e)}$ represent the ground (excited) state wavefunctions of the molecules, which interact with an electronic coupling strength of $V_{couple}$. **d, e,** Variation of the photon-induced tunneling current measured as a function of the delay between pulse-1 and pulse-2 with the nanotip of the STM positioned over the molecular lobes (red dot in the insets) of the PtPc (**d**) and the ZnPc (**e**) molecules. The nanotip was stabilized at a bias of 1 V and a constant tunneling current of 2 pA on the molecular lobes and was further approached by 140 pm for the PtPc and by 240 pm for the ZnPc molecules before starting the time-resolved measurements in the open feedback mode of the STM. The time traces in **d** and **e** were measured at a bias of 0 V and -1 V, respectively. The power of each laser pulse was set to be 120 μW and the acquisition time per delay point was 50 ms. The left insets in **d** and **e** indicate the modulation of the tunneling current in the narrow time window as annotated by the dashed

black rectangles. The right inset shows the topographic STM images measured at a bias of 1V with a constant tunneling current of 2 pA. Scale-bar indicates a spatial dimension of 1 nm. **f,** Variation of the photon-induced tunneling current measured as a function of the delay between pulse-1 and pulse-2 on bare three monolayers thick NaCl, ~1 nm away from the molecules. The nanotip was stabilized at 1 V and 2 pA on the molecular lobe of the PtPc molecule and was further approached on NaCl by 380 pm before starting the time-resolved measurements at a bias of -1.5 V in the open feedback mode of the STM. **g, h,** Comparison of the spectrum obtained when the tip is placed over the PtPc (**g**) and ZnPc (**h**) molecules as measured by electroluminescence (STML) with the FFT spectra retrieved from the time traces shown in **d** and **e**, respectively. The STML spectra were recorded with the nanotip placed over the molecular lobes (red dots in the insets of **d** and **e**) at a bias of -2.8 V and a constant tunneling current of 50 pA in absence of the laser pulses. **i**, Comparison of the far-field spectrum of the laser pulses (red curve) with the spectrum obtained by FFT of the time trace shown in **f** recorded on bare NaCl (blue curve).

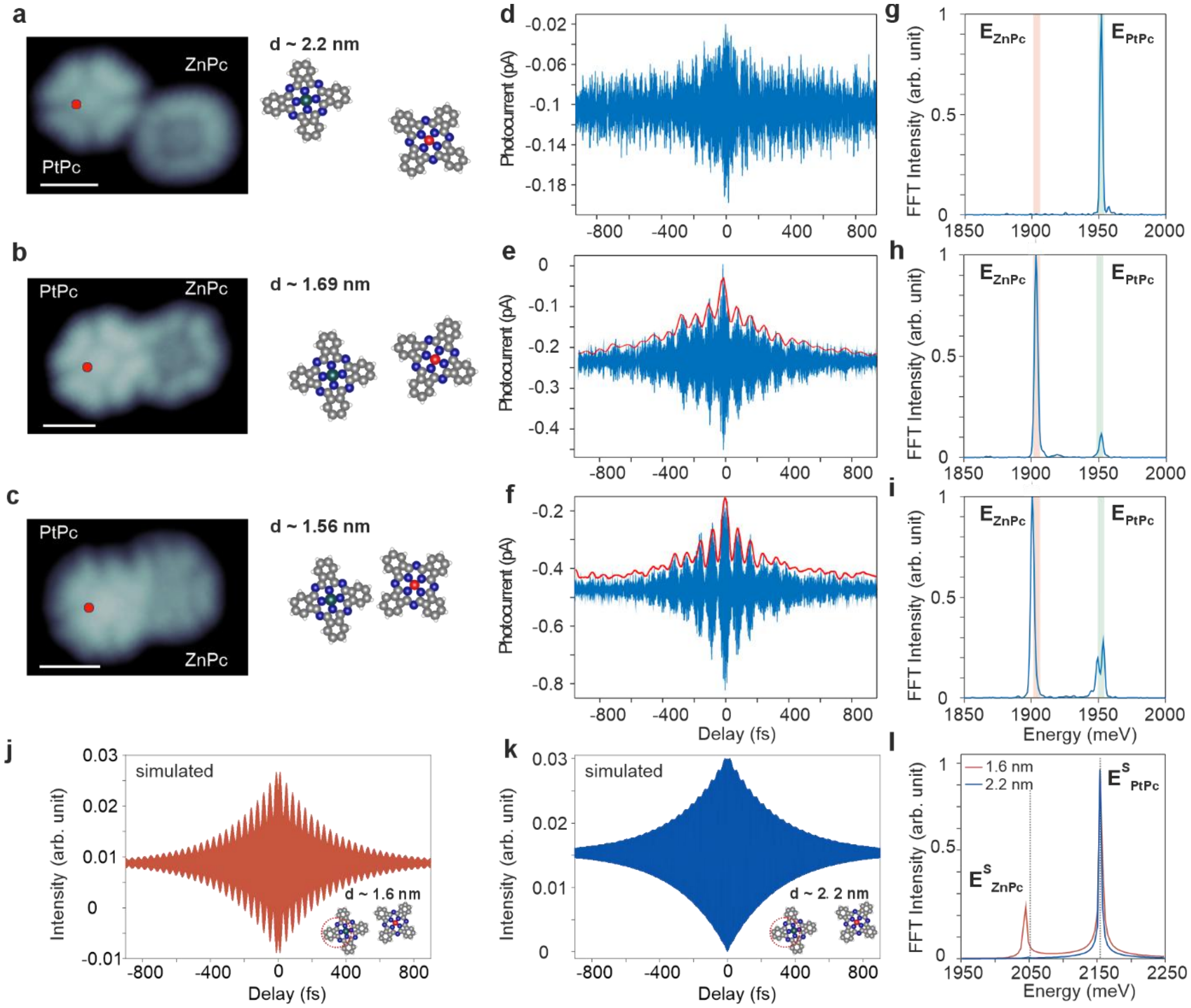

**Figure 2 | Wavelike coherent energy transfer between donor-acceptor molecules. a, b, c,** Left panels: Topographic STM images of donor-acceptor molecular system of PtPc and ZnPc molecules with varying intermolecular separation between them, measured at a bias of 1 V and a constant tunnelling current of 2 pA. Scale-bar indicates a spatial dimension of 1 nm. Right panels: Molecular structures depicting the relative orientations and the intermolecular separations between the two molecules in correspondence to the STM images in the left panels. The intermolecular separations are annotated to each donor-acceptor configuration, which is estimated to be the distance between the metal centres of the two molecules. **d, e, f,** Variation of the photon-induced tunnelling current measured as a function of the delay between pulse-1 and pulse-2 with the position of the nanotip of the STM during the measurements indicated by the red dots in **a-c,** respectively. Red-curves in **e** and **f** indicate the relatively slower quantum coherences (~80 fs) observed in the time-resolved measurements compared to the faster excitonic coherences (~2 fs) of the molecules. The nanotip was stabilized at 1 V and 2 pA at the position indicated by the red dot on the lobe of the PtPc molecule and was further approached by 140 pm, 120 pm and 40 pm in **d, e** and **f**, respectively, before starting the time-resolved measurements at a bias of -1V in the

open-feedback mode of the STM. The power of each laser pulse was set to be 60 μW and the acquisition time per delay point was ~30 ms. **g, h, i,** FFT spectra obtained from the time-resolved traces in **d-f**, respectively. Light red and green vertical bands in **g-i** indicate the spectral position of the native excitons of ZnPc ($E_{ZnPc}$) and PtPc ($E_{PtPc}$) molecules, respectively. **j, k,** Simulated temporal evolution of the local response of the PtPc-ZnPc molecules for intermolecular separation of 1.6 nm and 2.2 nm, respectively. The insets show the relative orientation and separation between the molecules used in the simulations. The dashed red-circles indicate the limits of integration of the laser-induced transition density variation, which qualitatively models the local collection of current of the nanotip in the experiments. **l,** FFT spectra retrieved from the simulations of the time-dependent populations of the excited electronic states of the molecules shown in **j** and **k**.

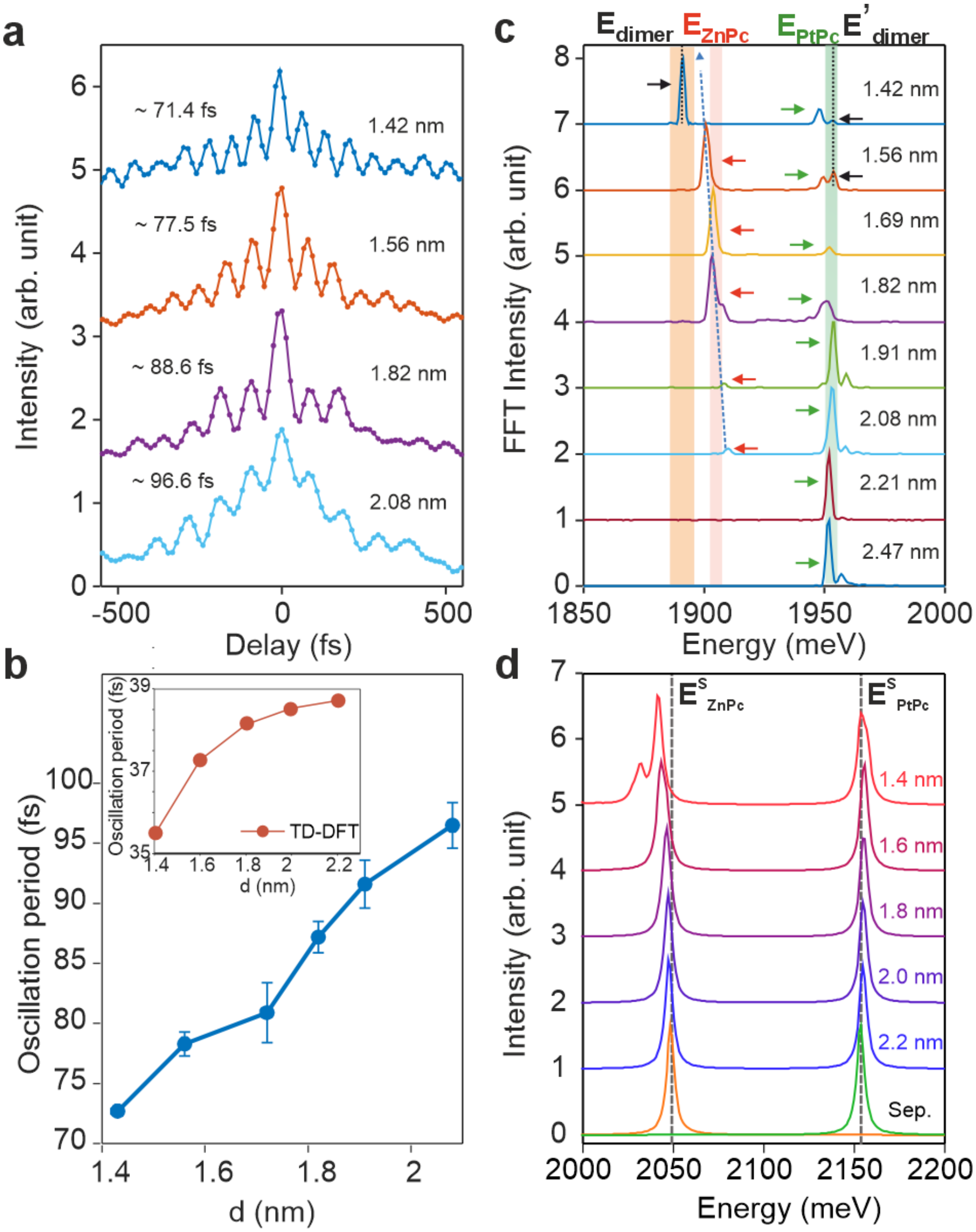

**Figure 3 | Controlling wavelike exciton-mediated energy transfer dynamics in donor-acceptor molecules. a,** A series of relatively slower quantum coherences observed in the time-resolved photocurrent measurements, similar to the coherences indicated by the red-curves in Fig. 2e and Fig. 2f, compared to the faster excitonic coherences of the molecules (~2 fs) for four intermolecular separations between the PtPc and ZnPc molecules. The curves are vertically shifted for clarity. The oscillation period of the observed quantum coherences and the intermolecular separation are annotated to each curve. **b,** Variation of the period of coherent oscillations in energy and exciton transfer as a function of the increasing intermolecular separations between the PtPc and ZnPc molecules. Error bars are the standard error. Inset shows the simulated variation of the period of the oscillation period extracted from the TDDFT state-energy splitting (cf, panel d). **c,**

Evolution of the FFT spectra retrieved from the time-resolved photocurrent measurements performed in the donor-acceptor molecular system of PtPc-ZnPc with varying intermolecular separations between the molecules. Time-resolved measurements were performed with the nanotip of the STM located over the molecular lobe of the PtPc molecule (left-panel of Fig. 2a) for every measurement. The nanotip was stabilized over the molecular lobe at a bias of 1V and a constant tunnelling current of 2 pA, and was further approached, before starting the measurements at a bias of -1V in the open feedback mode of the STM. The spectra are vertically shifted for clarity and the respective intermolecular separations are annotated to each curve. The colored vertical bands denote the position of the excitonic states of the individual molecules ZnPc (pink), PtPc (green) and the strongly coupled heterodimer ($E_{dimer}$, light orange). Dashed blue arrows indicate the spectral shifting of the excitonic states of the donor and acceptor molecules with reducing intermolecular separation. Red, green and black arrows indicate the spectral peaks corresponding to the excitons of ZnPc, PtPc and the strongly coupled molecules, respectively. **d,** Molecular spectra simulated by TDDFT for PtPc-ZnPc molecules with varying separations between them. The spectra are vertically shifted for clarity and the intermolecular separation is annotated to each curve. Dashed black vertical curves indicate the spectral position of the excitons of the individual molecules, as extracted from calculations of separated monomer shown as orange (ZnPc) and green (PtPc) curves.

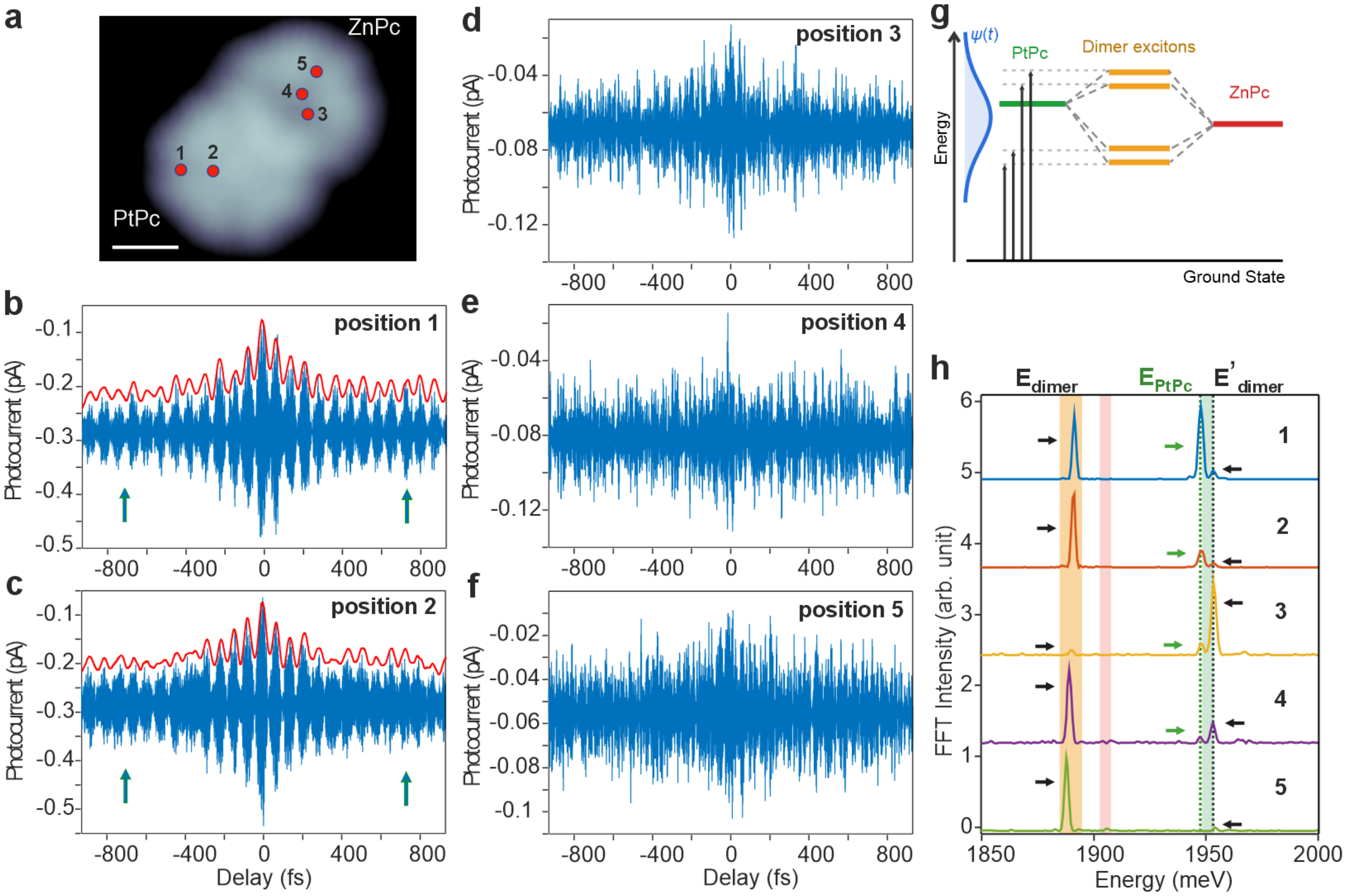

**Figure 4 | Coherent energy transfer in strongly coupled donor-acceptor molecules. a,** Topographic STM image of donor-acceptor (PtPc-ZnPc) molecules with the intermolecular separation of ~1.42 nm between them, measured at a bias of 1 V and a constant tunnelling current of 2 pA. Scalebar indicates a spatial dimension of 1 nm. **b-f,** Variation of the photon-induced tunnelling current measured as a function of the delay between pulse-1 and pulse-2 at five distinct positions of the nanotip of the STM over the PtPc-ZnPc molecules. The corresponding positions of the nanotip are annotated in the topographic STM image in **a**. The nanotip was stabilized over the molecular lobe at a bias of 1V and a constant tunnelling current of 2 pA, and was further approached by 100 pm (positions 1 and 2) and 200 pm (positions 3, 4 and 5), before starting the measurements at a bias of -1V in the open feedback mode of the STM. The power of the laser pulses was set to be 60 μW. The red curves in **b** and **c** show the slowly varying quantum coherence compared to the faster excitonic coherences of the molecules (~2 fs). **g,** Optical excitation of the excitons in the strongly interacting molecules can create coherences (blue wavepacket) among a multitude of the delocalized ($E_{dimer}$ and $E'_{dimer}$) and localized (native) states, as indicated by the vertical arrows. The delocalized states between the molecules are indicated by yellow horizontal lines. **h,** FFT spectra retrieved from the time-resolved measurements in **b-f.** The spectra are vertically shifted for clarity and the corresponding positions of the nanotip are annotated from 1 to 5. The colored vertical bands indicate the positions of the excitons of ZnPc (pink), PtPc (green) and the electronically coupled molecules (light orange). Black arrows indicate the spectral positions of excitons arising from the strong intermolecular coupling.

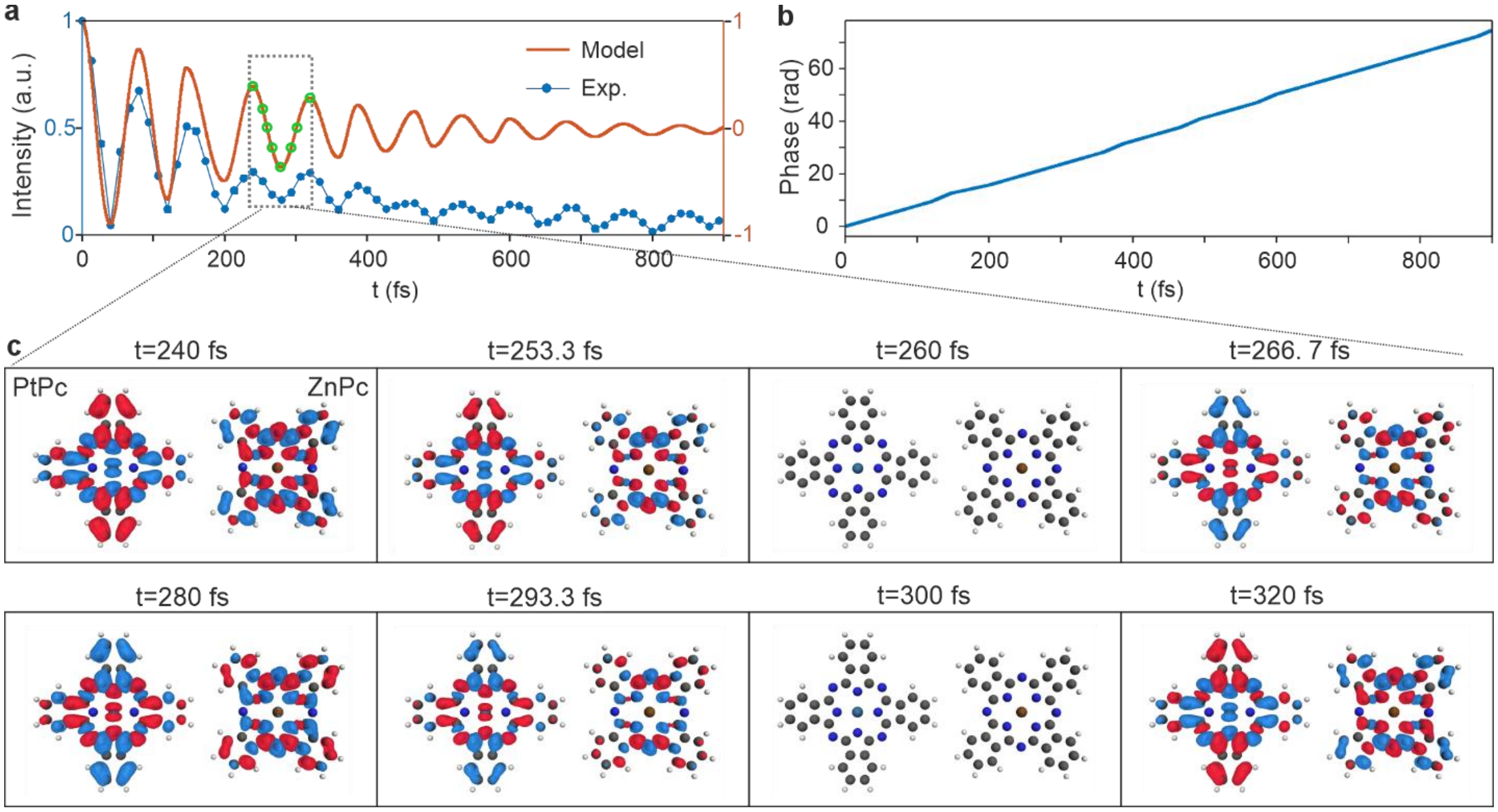

**Figure 5 | Reconstruction of the excitonic wavepacket motion. a,** Experimentally recorded quantum coherence between the excitonic states of PtPc and ZnPc molecules separated by ~1.56 nm (blue dots, Fig. 3a). The red-curve is the sinusoidal fitting of the quantum coherence with the experimentally retrieved decoherence time of the excitonic states. The maximum amplitude of both the curves has been rescaled to enable a direct comparison. **b,** Quantum phase of the excitonic coherence as retrieved from the experimental curve shown in **a**. **c,** Snapshots of the excitonic wavepacket motion at several instants of time as indicated by the light-green dots in **a.** The instants of time are also annotated on top of each panel. Red and blue isosurfaces correspond to the density of $\rho = +1 \times 10^{-5}$ and $-1 \times 10^{-5}$ (arbitrary units), respectively. The wavepacket flips its direction of motion every half-period of the coherent energy transfer and vanishes at 260 fs and 300 fs. In each panel, the PtPc molecule is on the left, whereas the ZnPc molecule is on the right. The excitonic wavepacket motion is overlaid on top of the ball-stick model of the molecules.

**Supplementary Materials for**

# Spatiotemporal observation of quantum coherent energy transfer in a single donor-acceptor molecular pair

Caiyun Chen[1]†, Michele Pisarra[2,3]†, Giulio Cerullo[4,5], Klaus Kern[1], Fernando Martin[6,7,8]*, Manish Garg[1,]*

[1]Max Planck Institute for Solid State Research, Heisenbergstr. 1, 70569 Stuttgart, Germany

[2]Dipartimento di Fisica, Università della Calabria, Via P. Bucci, cubo 30C, 87036, Rende (CS), Italy

[3]INFN-LNF, Gruppo Collegato di Cosenza, Via P. Bucci, cubo 31C, 87036, Rende (CS), Italy

[4]Dipartimento di Fisica, Politecnico di Milano, Milano, Italy

[5]Istituto di Fotonica e Nanotecnologie – Consiglio Nazionale delle Ricerche, Milano, Italy

[6]Instituto Madrileño de Estudios Avanzados en Nanociencia (IMDEA Nano), Faraday 9, Cantoblanco, 28049 Madrid, Spain

[7]Departamento de Química, Facultad de Ciencias, Módulo 13, Universidad Autónoma de Madrid, 28049 Madrid, Spain

[8]Instituto de Física de la Materia Condensada (IFIMAC), Universidad Autónoma de Madrid, 28049 Madrid, Spain

*Corresponding authors. Email: mgarg@fkf.mpg.de and fernando.martin@imdea.org

†These authors contributed equally to this work: C. Chen and M. Pisarra

## Sample and tip preparation

The experiments were conducted in a home-built scanning tunneling microscope (STM) operating in ultra-high vacuum conditions ($\sim 5\times10^{-11}$ mbar) and at liquid-helium temperature (~11 K). The Ag(111) substrate was prepared by repeated cycles of sputtering with Ar+ ions (~1.0 keV) and thermal annealing (~450 °C). Ag nanotips prepared by electrochemical etching were used in all the experiments. Zinc phthalocyanine (ZnPc) and platinum phthalocyanine (PtPc) molecules were thermally evaporated onto the NaCl covered Ag(111) surface using a homemade evaporator while maintaining the substrate at ~11 K.

## Optical Setup

The laser pulses from an ultrabroadband Ti:Sa oscillator (repetition rate ~80 MHz, bandwidth ~ 690 to 1050 nm) were spectrally broadened by propagation through a photonic crystal fiber (PCF). A pair of double angled chirped dielectric mirrors temporally compressed the super-continuum emanating from the PCF (Fig. S1). The spectrum of the supercontinuum spanned from ~500 to 1400 nm. The details of the temporal characterization of the laser pulses by second-harmonic generation-based frequency-resolved optical gating (FROG) can be found in an earlier work (Ref. 34, main-text). The laser pulses were spectrally filtered in the range of ~610 to 675 nm by a combination of short and long pass filters before being directed to the STM junction. The laser pulses were focused onto the STM junction by a biconvex lens of 7.5 cm focal length, which was mounted inside the UHV chamber. The spectral chirp introduced by the window of the STM, biconvex lens and the propagation of laser pulses in air was pre-compensated by multiple reflections off the surface of the double angled chirped dielectric mirrors.

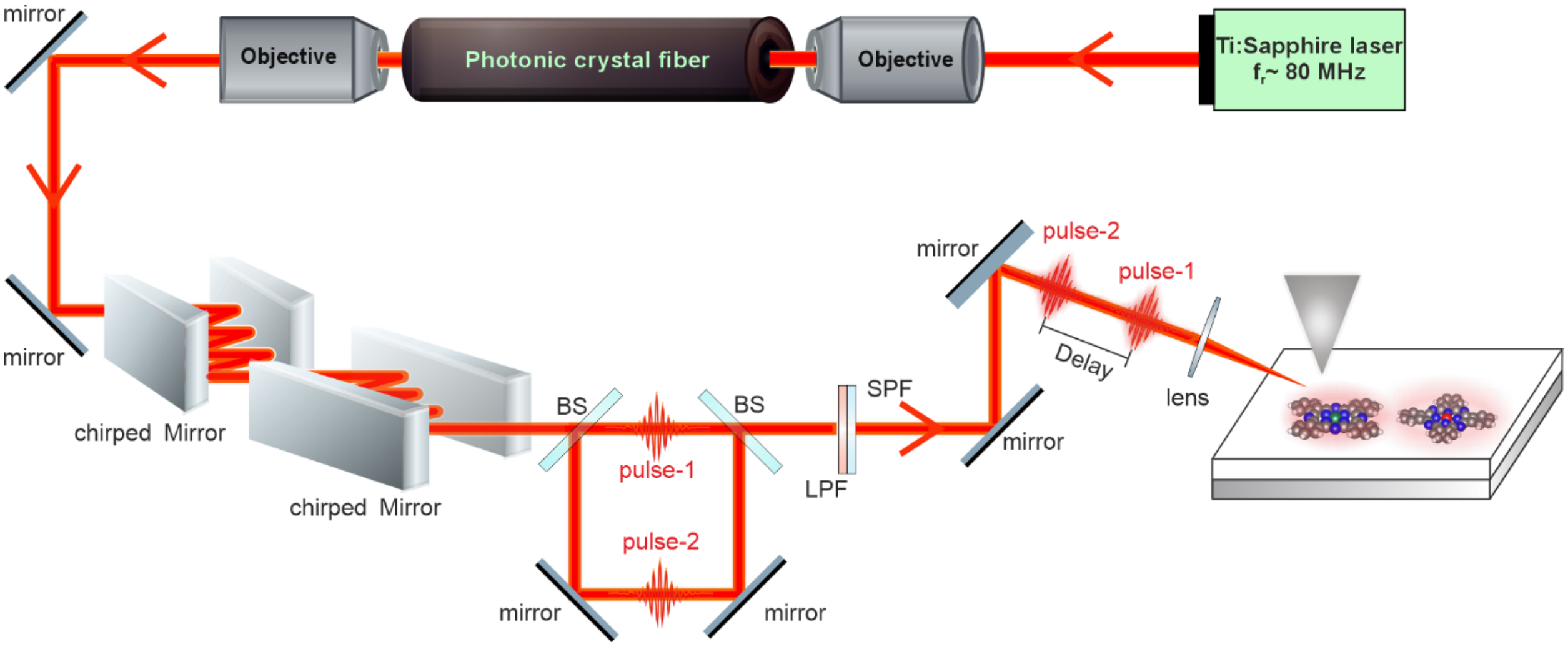

**Fig. S1 | Experimental setup.** In the time-resolved measurements, two time-delayed laser pulses (pulse-1 and pulse-2) in the spectral range spanning from ~ 610 to 675 nm were combined and

focused onto the STM junction by a biconvex lens of focal length of 7.5 cm. BS: Beam splitter; SPF: Short-pass filter; LPF: Long-pass filter.

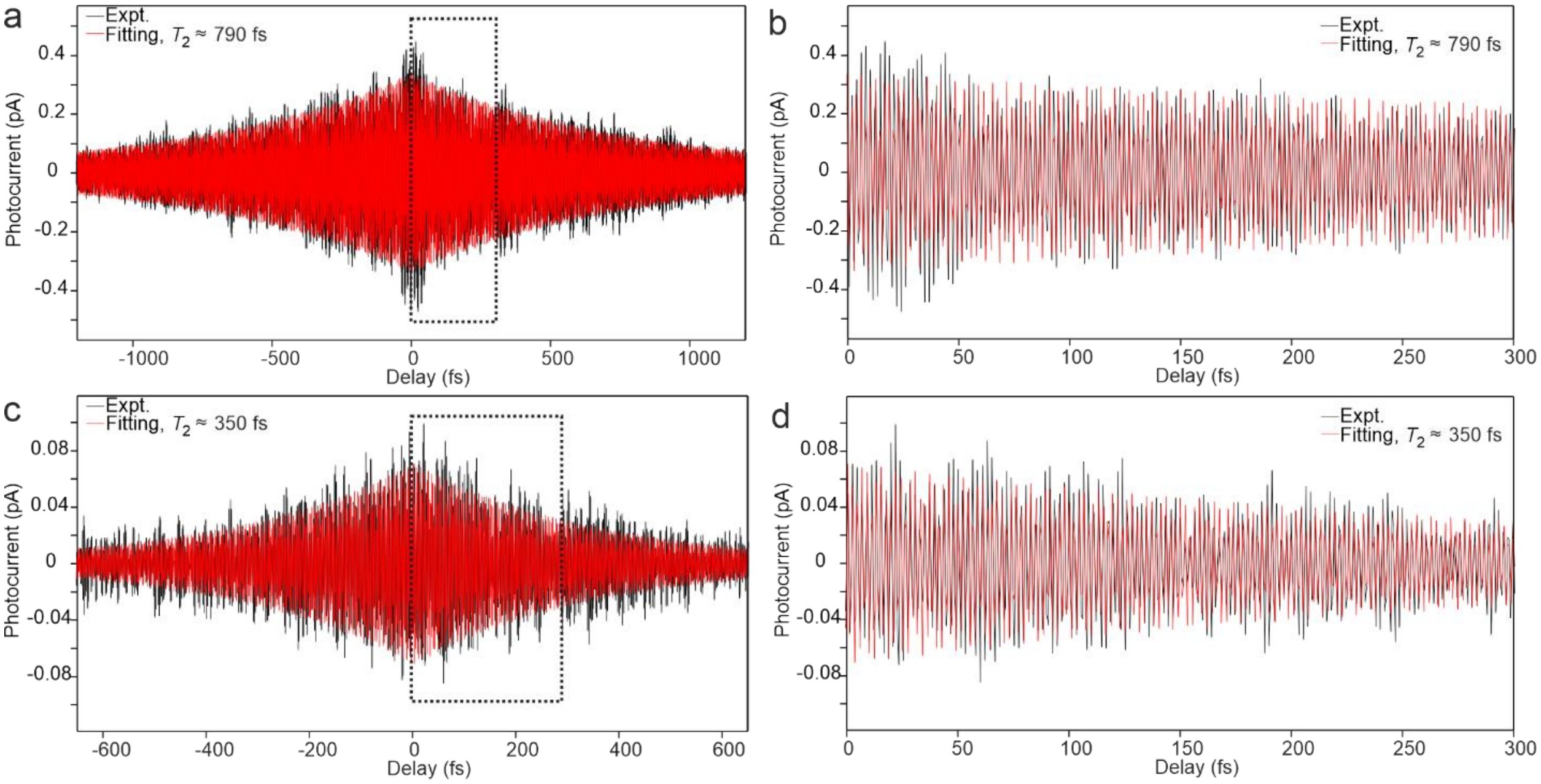

**Fig. S2 | Quantum decoherence of excitons in individual PtPc and ZnPc molecules on 3 ML NaCl/Ag(111).** **a,** Ultrafast photon-induced tunneling current measured on the lobe of a single PtPc molecule as a function of the delay between pulse-1 and pulse-2. The nanotip was stabilized at 1 V and 2 pA on the molecular lobe (Fig. 1d, main-text) and was further approached by 140 pm before starting the time-resolved measurements at a bias of 0 V in the open feedback mode of the STM. The non-oscillatory DC component of the photocurrent has been removed from the time traces. The decoherence time $T_2$ was extracted by fitting the time trace to the function $I = \cos(\omega_0\tau)*\exp(-|\tau|/T_2)$, where $\omega_0$ corresponds to the excitonic transition frequency, and $\tau$ is the time delay between the pulses. The experimental data is shown in the black curve, whereas the fitted curve is shown in red. **b,** A zoom-in of the time traces in **a** in the time window indicated by the dashed black rectangle in **a**. **c**, Ultrafast photon-induced tunneling current measured on the lobe of a single ZnPc molecule (Fig. 1e, main-text) as a function of the delay between pulse-1 and pulse-2. The nanotip was stabilized at 1 V and 2 pA on the molecular lobe and was further approached by 240 pm before starting the time-resolved measurements at a bias of -1V in the open feedback mode of the STM. $T_2$ was extracted by fitting the time trace using the same function as in **a**. The experimental data is shown in the black curve, whereas the fitted curve is shown in red. **d,** A zoom-in of the time traces in **c** in the time window indicated by the dashed black rectangle in **c**.

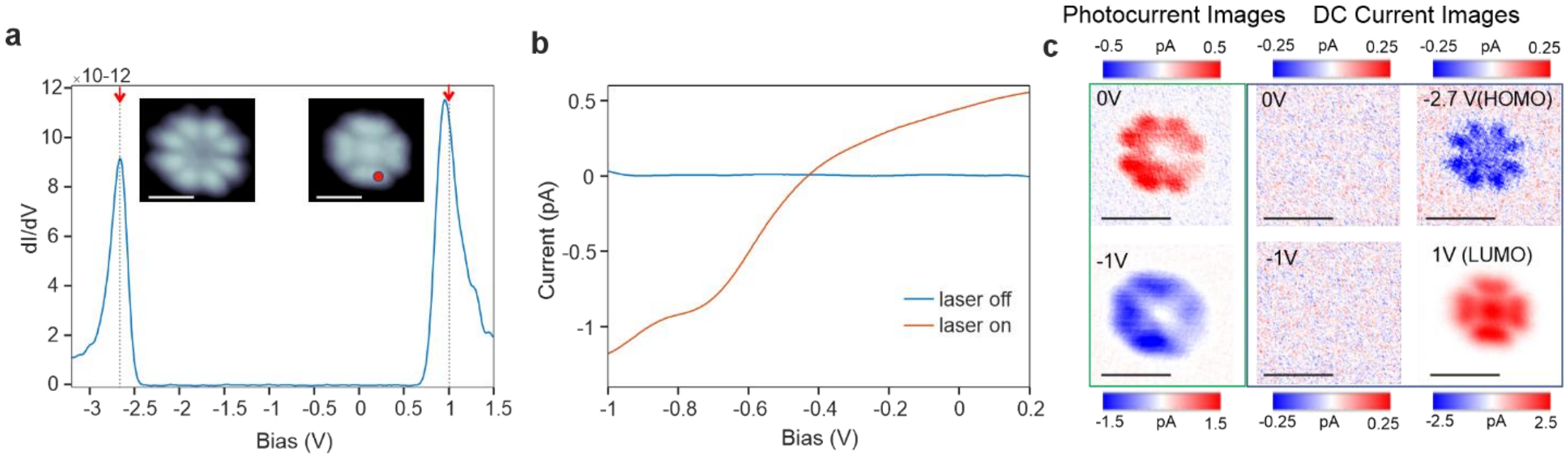

**Fig. S3 | Ultrafast photon-induced tunneling in a single PtPc molecule. a,** Differential conductance (dI/dV) spectrum of a single PtPc molecule, measured at the nanotip position indicated by the red dot in the inset STM image. The insets show the topographic STM images measured at the bias of −2.8 V and 1V, corresponding to the highest-occupied and lowest-unoccupied molecular orbitals (HOMO and LUMO), respectively. **b,** Comparison of the variation of the tunneling current as a function of the applied bias (I-V curve) in presence (orange curve) and absence (blue curve) of the laser pulses in the bias range from −1 V to 0.2 V. Before acquiring the curve, the nanotip was stabilized at 1 V and 2 pA on the molecular lobe, and then approached by 140 pm for both the measurements. The power of the laser pulse was set to be 120 μW. **c,** Constant-height STM current images of an individual PtPc molecule on 3-ML NaCl acquired at the biases indicated in the respective panels. The images enclosed by the green box (left-most panels) show ultrafast photocurrent maps recorded under illumination with laser pulses at a power of 120 μW. Before acquiring the images, the nanotip was stabilized at 1 V and 2 pA on the molecular lobe (red dot in **a**), and then approached by 160 pm. The images enclosed by the blue box (middle and right-most panels) show DC tunneling current images acquired in the absence of laser pulses. The DC current images were measured after stabilizing the nanotip on the molecular lobe (red dot in **a**) at 1 V and 2 pA, and further approached by 160 pm before starting the measurements to enable a direct comparison with the photocurrent images. All images were acquired in the constant-height (open feedback) mode of the STM. Scale bar: 1 nm.

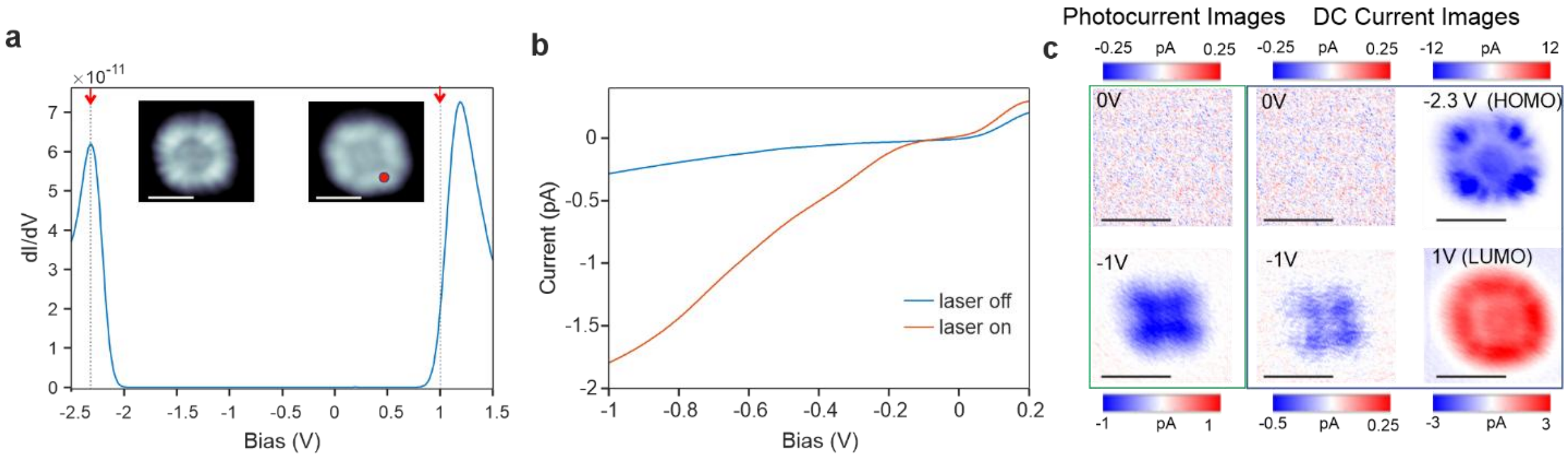

**Fig. S4 | Ultrafast photon-induced tunneling in a single ZnPc molecule. a,** Differential conductance (dI/dV) spectrum of a single ZnPc molecule, measured at the nanotip position indicated by the red dot in the inset STM image. The insets show the topographic images measured at the bias of −2.3 V and 1V, corresponding to the highest-occupied and lowest-unoccupied molecular orbital (HOMO and LUMO), respectively. **b,** Comparison of the variation of the tunneling current as a function of the applied bias (I-V curve) in presence (orange curve) and absence (blue curve) of the laser pulses in the bias range from −1 V to 0.2 V. Before acquiring the curve, the nanotip was stabilized at 1 V and 2 pA on the molecular lobe, and then approached by 220 pm. The power of the laser pulse was set to be 140 μW. **c,** Constant-height STM current images of an individual ZnPc molecule on 3-ML NaCl acquired at the biases indicated in the respective panels. The images enclosed by the green box (left-most panels) show ultrafast photocurrent maps recorded under illumination with laser pulses at a power of 140 μW. Before acquiring the images, the nanotip was stabilized at 1 V and 2 pA on the molecular lobe (red dot in **a**), and then approached by 240 pm. The images enclosed by the blue box (middle and right-most panels) show DC tunneling current images acquired in the absence of laser pulses. The DC current images were measured after stabilizing the nanotip on the molecular lobe (red dot in **a**) at 1 V and 2 pA, and further approached by 240 pm before starting the measurements to enable a direct comparison with the photocurrent images. All images were acquired in the constant-height (open feedback) mode of the STM. Scale bar: 1 nm.

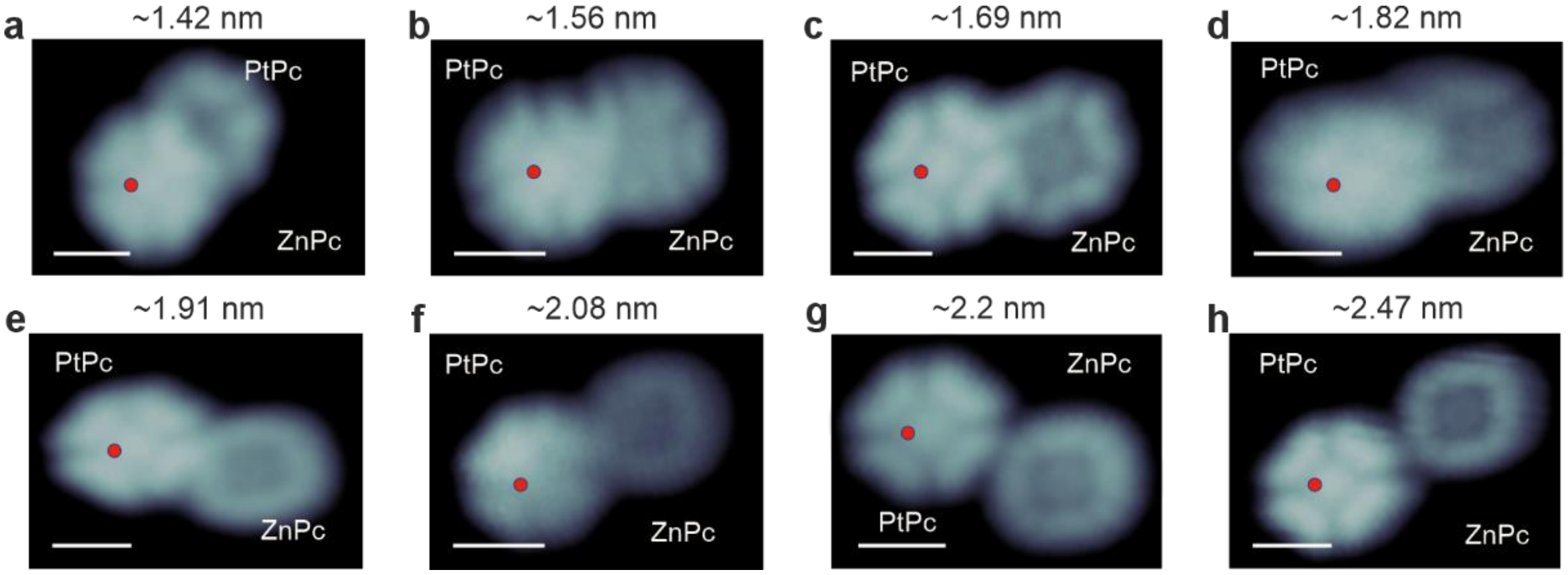

**Fig. S5 | Topographic STM images of PtPc-ZnPc molecules with varying intermolecular separations. a-h,** Topographic STM images of PtPc-ZnPc molecules measured at a constant tunneling current of 2 pA and at a bias of 1 V. The annotated red dots indicate the positions of the nanotip of the STM at which the measurements in Fig. 3 in main-text were performed. The estimated separation between the molecules is annotated on top of each panel. Scale bars indicate a dimension of 1 nm.

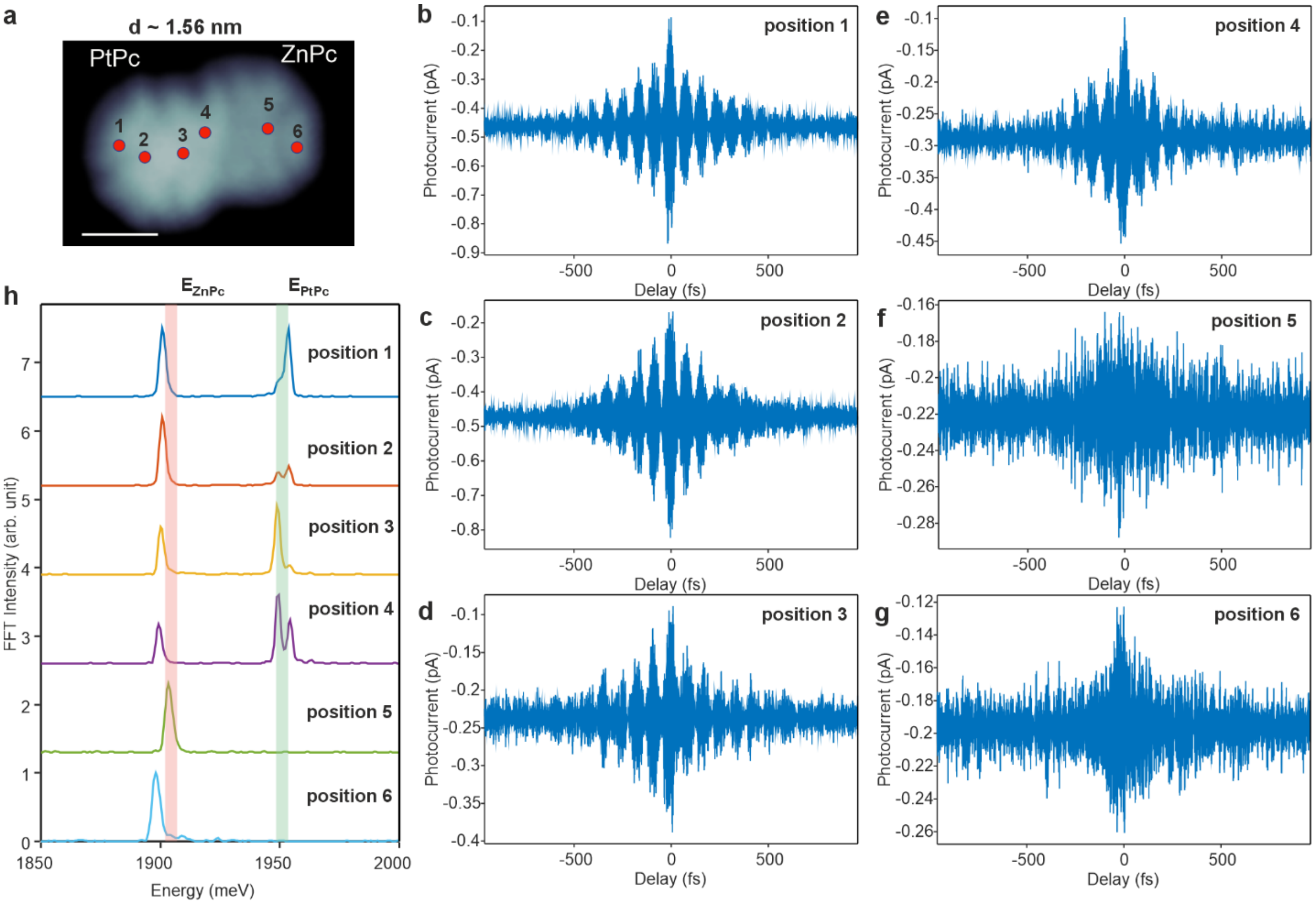

**Fig. S6 | Modulation of wavelike energy transfer with the position of nanotip over the PtPc-ZnPc molecules (*d* ~1.56 nm). a,** Topographic STM image of PtPc-ZnPc molecules, with the intermolecular separation between them estimated to be ~1.56 nm, measured at a constant tunneling current of 2 pA and at a bias of 1V. **b-g,** Variation of the photon-induced tunnelling current as a function of the delay between pulse-1 and pulse-2 at six distinct positions of the nanotip of the STM over the PtPc-ZnPc molecules. The corresponding positions of the nanotip are annotated (numbered 1 to 6) in the STM image in **a**. The nanotip was stabilized over the molecular lobe of PtPc at a bias of 1V and a constant tunnelling current of 2 pA, and was further approached by 80 pm (positions #1, #3 and #4), 40 pm (position #2), 120 pm (position #5) and 140 pm (position #6), respectively, before starting the measurements at a bias of -1V in the open feedback mode of the STM. The power of both the laser pulses was set to be 60 μW. **h,** FFT spectra retrieved from the time-resolved measurements in **b-g**. The spectra are vertically shifted for clarity and the corresponding positions of the nanotip are annotated from 1 to 6. The coloured vertical bands indicate the positions of the excitonic states of ZnPc (pink, width ~5 meV) and PtPc (green, width ~5 meV) molecules.

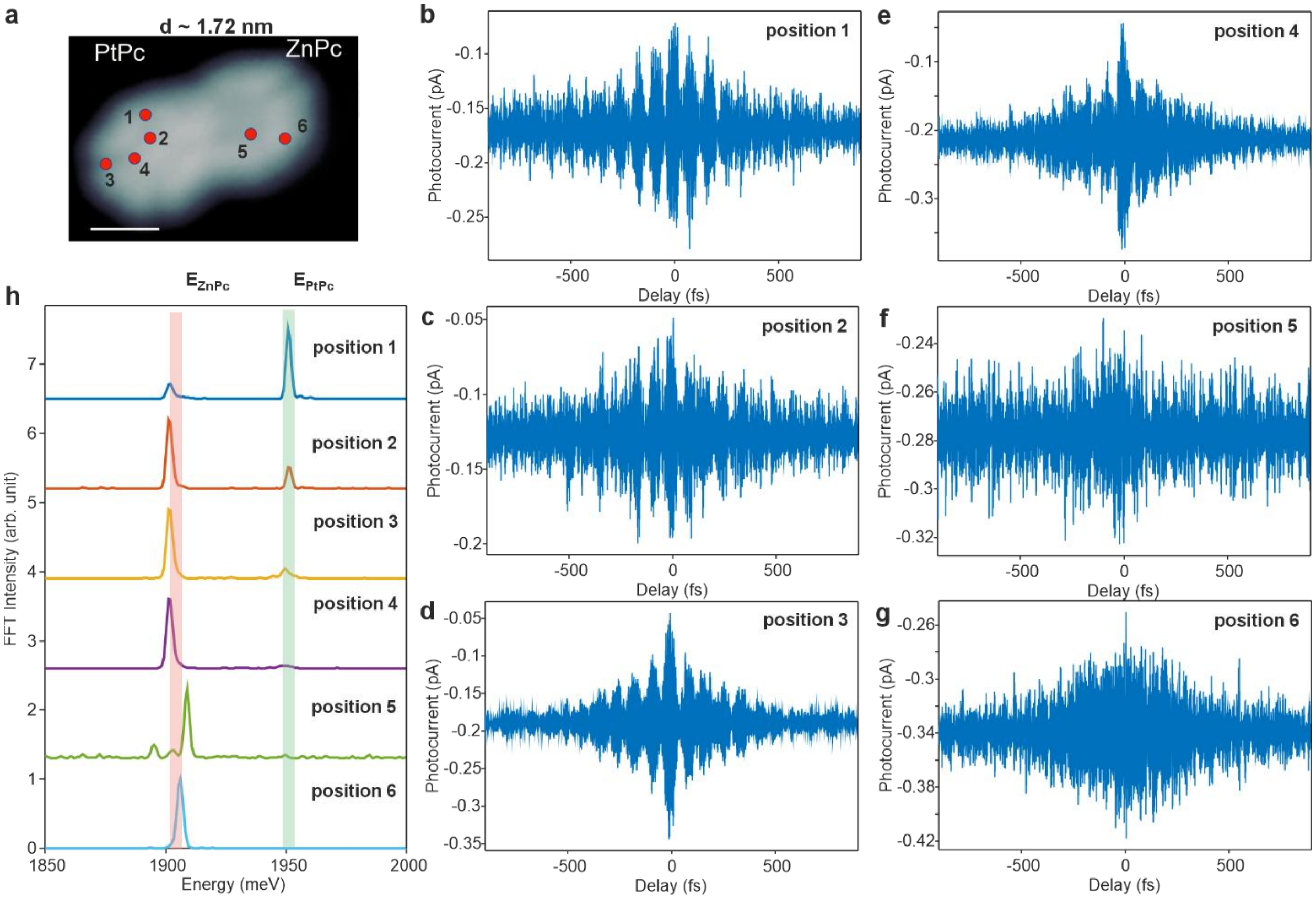

**Fig. S7 | Modulation of wavelike energy transfer with the position of nanotip over the PtPc-ZnPc molecules ($d$ ~1.72 nm).** **a,** Topographic STM image of PtPc-ZnPc molecules, with the intermolecular separation between them estimated to be ~1.72 nm, measured at a constant tunneling current of 2 pA and at a bias of 1V. **b-g,** Variation of the photon-induced tunnelling current as a function of the delay between pulse-1 and pulse-2 at six distinct positions of the nanotip of the STM over the PtPc-ZnPc molecules. The corresponding positions of the nanotip are annotated (numbered 1 to 6) in the STM image in **a**. The nanotip was stabilized over the molecular lobe of PtPc at a bias of 1V and a constant tunnelling current of 2 pA, and was further approached by 140 pm (positions #1, #2), 120 pm (positions #3, #4), 200 pm (position #5) and 220 pm (position #6), respectively, before starting the measurements at a bias of -1V in the open feedback mode of the STM. The power of the laser pulses was set to be 80 μW. **h,** FFT spectra retrieved from the time-resolved measurements in **b-g**. The spectra are vertically shifted for clarity and the corresponding positions of the nanotip are annotated from 1 to 6. The coloured vertical bands indicate the positions of the excitonic states of ZnPc (pink, width ~5 meV) and PtPc (green, width ~5 meV) molecules.

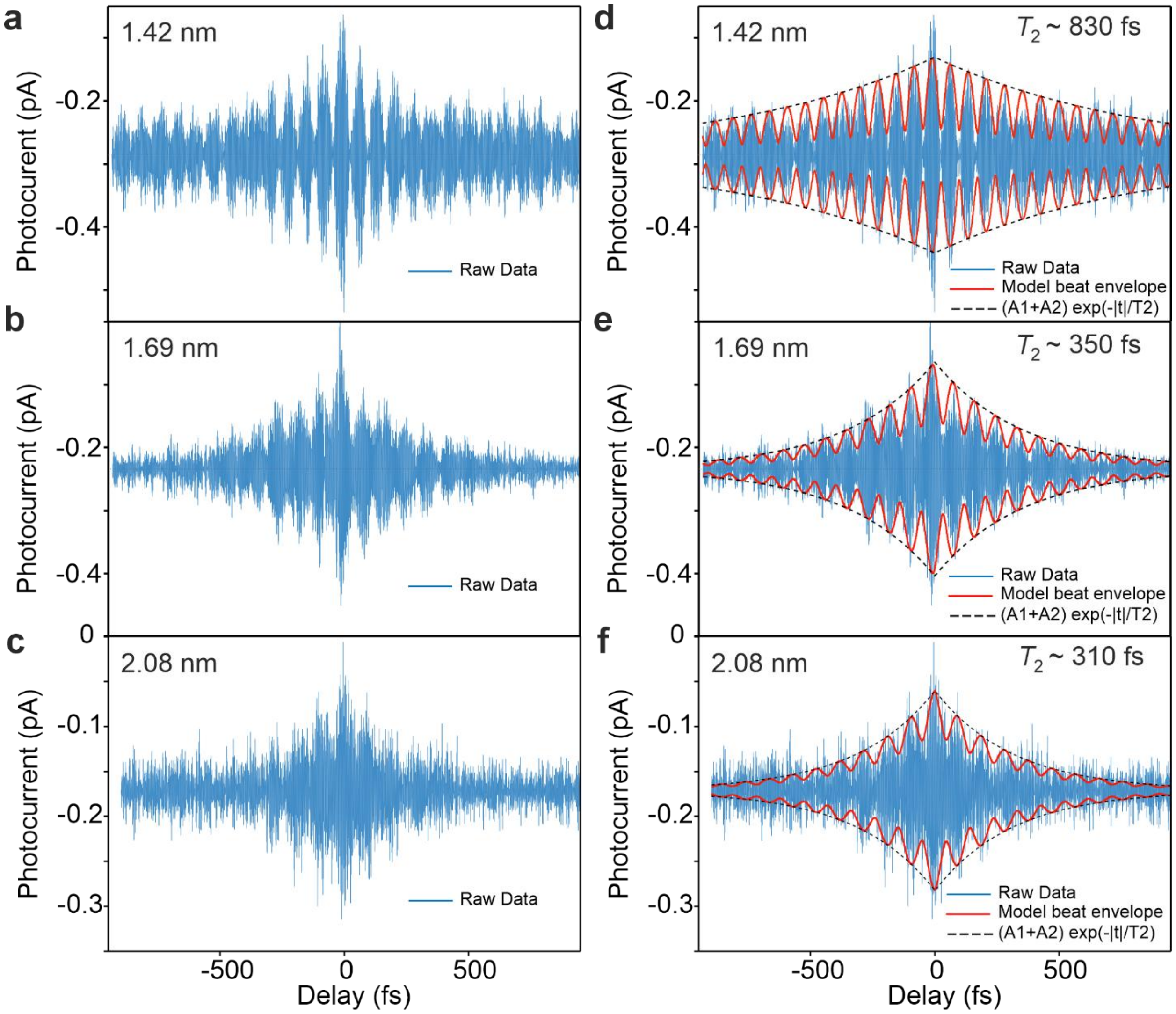

**Fig. S8 | Decoherence time of the quantum coherent oscillations with varying intermolecular separation between the PtPc and ZnPc molecules. a**, **b, c,** Time-resolved photocurrent traces measured at intermolecular separations of 1.42, 1.69 and 2.08 nm, respectively. **d, e, f,** Corresponding traces (blue) overlaid with the fitted beat envelopes. The raw traces were fitted directly using a two-frequency model with a shared effective decay time: $\boldsymbol{I}(\boldsymbol{\tau}) = \boldsymbol{C} + \mathbf{exp}[-|\boldsymbol{\tau}|/\boldsymbol{T}_{\mathbf{2},\mathrm{eff}}]\sum_{j=1}^{2} \boldsymbol{A}_{\boldsymbol{j}} \mathbf{cos}(\boldsymbol{E}_{\boldsymbol{j}}\boldsymbol{\tau}/\hbar + \boldsymbol{\varphi}_{\boldsymbol{j}})$. Here, $\boldsymbol{\tau}$ is the interpulse delay, $\boldsymbol{C}$ is the photocurrent background, and $\boldsymbol{E}_{\boldsymbol{j}}$, $\boldsymbol{A}_{\boldsymbol{j}}$ and $\boldsymbol{\varphi}_{\boldsymbol{j}}$ are the exciton energy, amplitude and phase of component $\boldsymbol{j}$, respectively. Red curves show the upper and lower envelopes of the quantum coherence calculated from the fitted model. Black dashed curves indicate the exponential bounds $\boldsymbol{C} \pm (\boldsymbol{A}_{\mathbf{1}} + \boldsymbol{A}_{\mathbf{2}})\mathbf{exp}[-|\boldsymbol{\tau}|/\boldsymbol{T}_{\mathbf{2},\mathrm{eff}}]$. The effective decoherence times for the coherent oscillations are ~830 fs, 350 fs and 310 fs at intermolecular separations of 1.42 nm, 1.69 nm and 2.08 nm, respectively.

# Density functional theory (DFT) and Time-Dependent Density Functional Theory (TDDFT) simulations

Ab initio calculations have been performed with the Gaussian 16 program package [1]. We carried out restricted all electron calculations using the B3LYP functional [2] and the 631G+(d,p) [3] basis, including the Grimme D3 [4] van der Waals correction (both in the dimer and in the monomer calculations for consistency). The core electrons of the Pt atom have been treated using the GenECP pseudopotential method [5], as implemented in Gaussian. In the PtPc-ZnPc dimer case, we analyzed several inter-molecular distances by fixing the distance between the metallic centers and relaxing all other degrees of freedom. It is important to stress that, given the high number of atoms involved, we found several equilibrium configurations starting from inequivalent initial conditions (for example, with different orientation of the molecular arms). In line with the experimental observation, we only considered the cases where the PtPc and ZnPc molecules lie in the same plane.

The electronic excitation spectra were obtained within a TD-DFT approach [6] at the 631G-B3LYP level, obtaining up to the 20th transition. The transition densities were obtained using the Multiwfn post processing program [7]. Some molecular structures and graphical representations of the molecular orbitals and transition densities were prepared using GaussView 6.1.1 [8]. The production of the animated graphic objects as well as some other graphical representations have been obtained using the pyvista package [9].

## Single PtPc and ZnPc molecules

In Fig.S9, we show the frontier orbitals (HOMO and LUMO) for the PtPc and the ZnPc molecules. In both cases, there are two degenerate LUMOs.

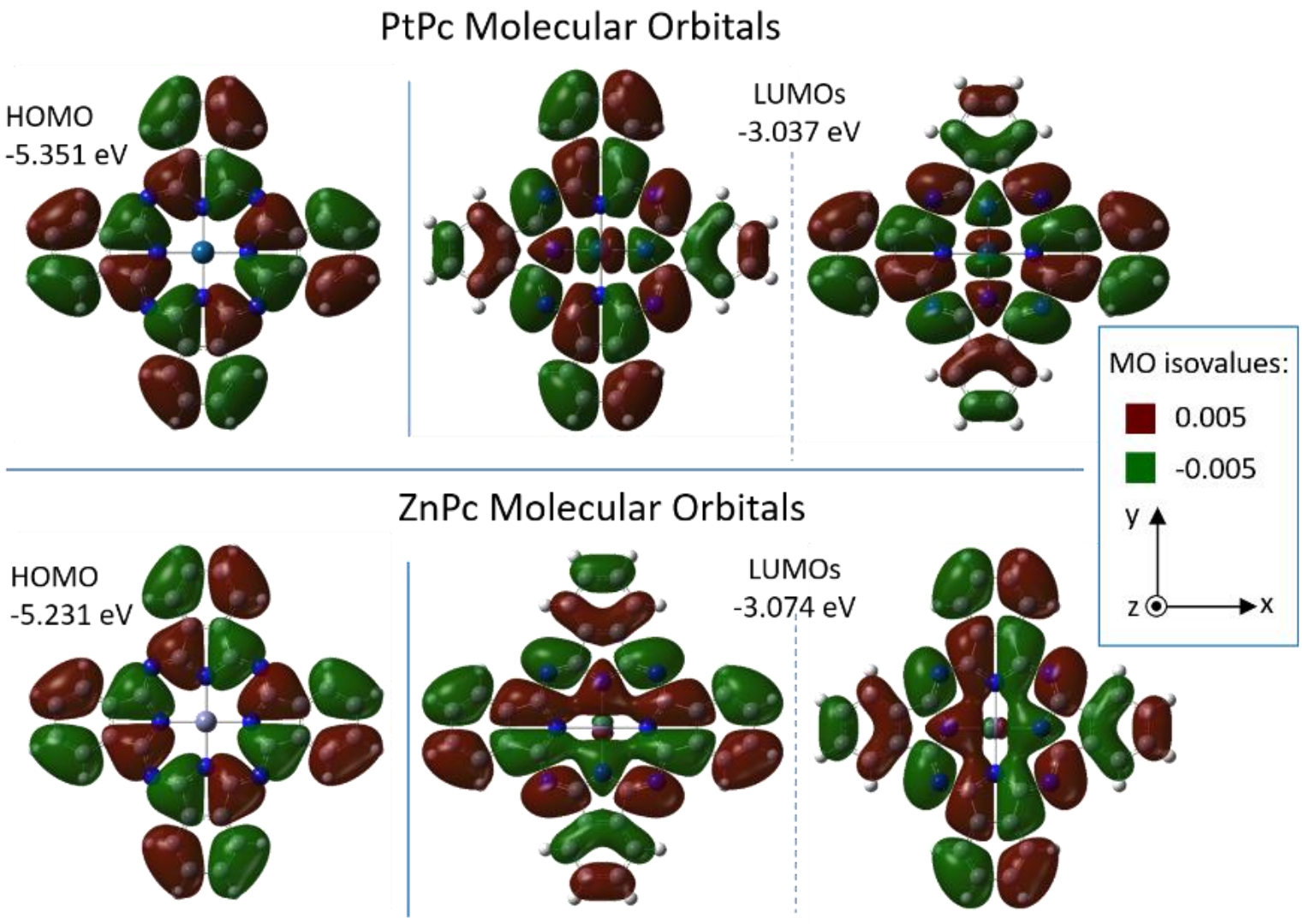

**Fig. S9 | Frontier Molecular Orbitals and orbital energies of the PtPc (upper panels) and ZnPc (lower panels)**. Only the top view is given. All the shown orbitals are odd upon reflection

over the molecular plane (z=0). The inset on the right-hand side gives the Cartesian axes orientation used in the MO picture and the color code.

In Table 1 and Table 2, we report the first five singlet excited states of the PtPc and ZnPc molecules as obtained via TD-DFT (we carried out spin-restricted calculations and focused on spin-allowed transitions only). In all cases, we report the excited states energy in eV and the corresponding conversion to nm. We also report the transition dipole moment, in atomic units (au), and the oscillator strength of the ground to excited state electronic transition. Both metal phthalocyanines have two degenerate optically active excited states (states 1 and 2), in the 0-2.5 eV energy window. The transition densities for these two excited states are given in Figures S10 and S11, in the case of the PtPc and ZnPc, respectively.

Table 1: PtPc singlet excited states as obtained by TD-DFT

| State | Energy (eV) | Wavelength (nm) | Transition dipole moment d(au) | | | Oscillator Strength |
| --- | --- | --- | --- | --- | --- | --- |
| | | | $d_x$ | $d_y$ | $d_z$ | |
| 1 | 2.1537 | 576 | 2.8462 | 0 | 0 | 0.4275 |
| 2 | 2.1537 | 576 | 0 | 2.8462 | 0 | 0.4274 |
| 3 | 2.6605 | 466 | 0 | 0 | 0 | 0 |
| 4 | 2.7219 | 456 | 0 | 0 | 0 | 0 |
| 5 | 2.8126 | 441 | 0 | 0 | 0 | 0 |

Table 2: ZnPc singlet excited states as obtained by TD-DFT

| State | Energy (eV) | Wavelength (nm) | Transition dipole moment d(au) | | | Oscillator Strength |
| --- | --- | --- | --- | --- | --- | --- |
| | | | $d_x$ | $d_y$ | $d_z$ | |
| 1 | 2.0491 | 605 | 0 | -2.9257 | 0 | 0.4297 |
| 2 | 2.0491 | 605 | -2.9259 | 0 | 0 | 0.4295 |
| 3 | 3.1562 | 393 | 0 | 0 | 0 | 0 |
| 4 | 3.1562 | 393 | 0 | 0 | 0 | 0 |
| 5 | 3.3172 | 374 | 0 | 0 | 0 | 0 |

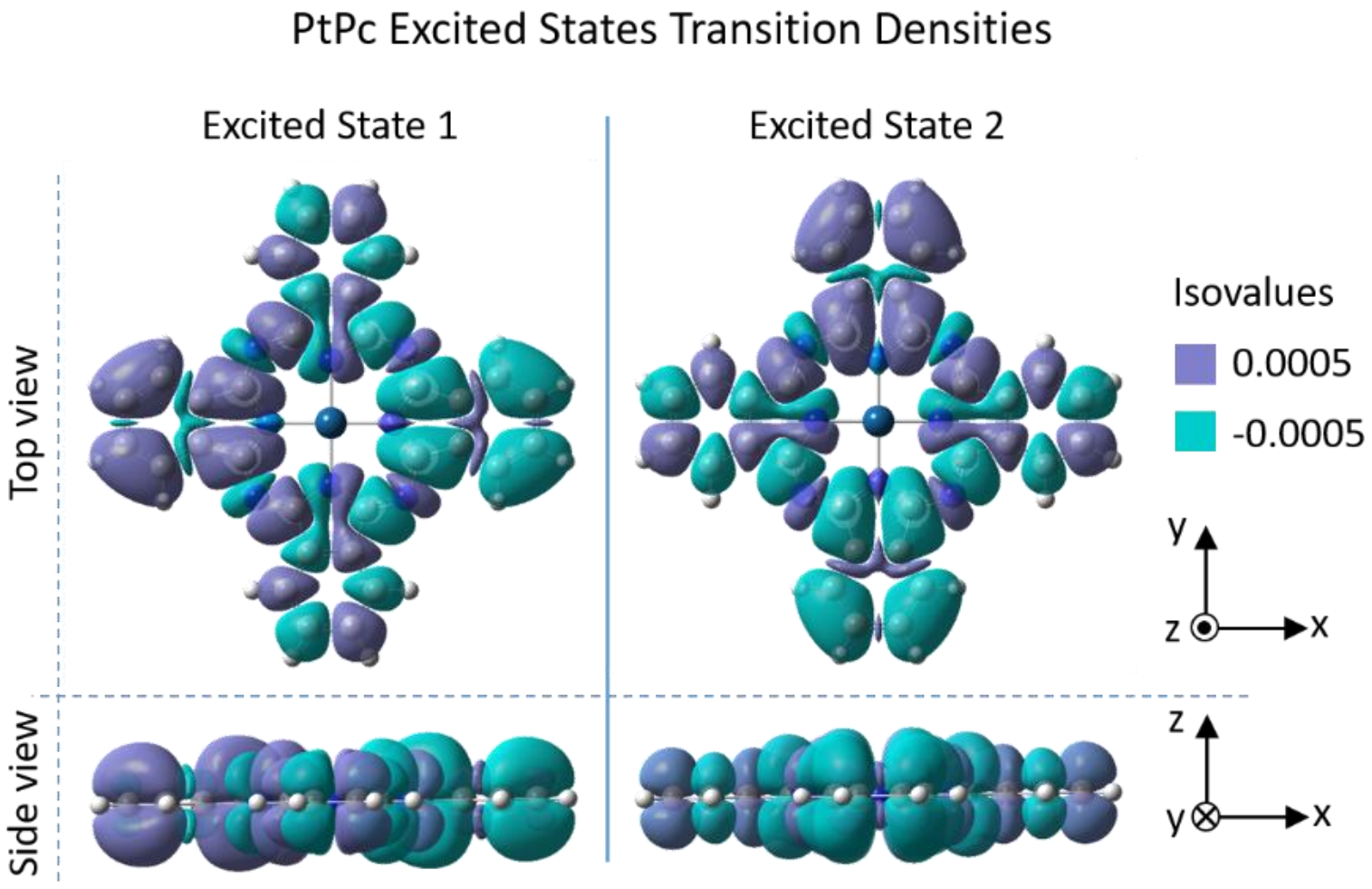

**Fig. S10 | Transition density of the two optically active lowest lying excited states for the PtPc molecule**. Top views and side views are given.

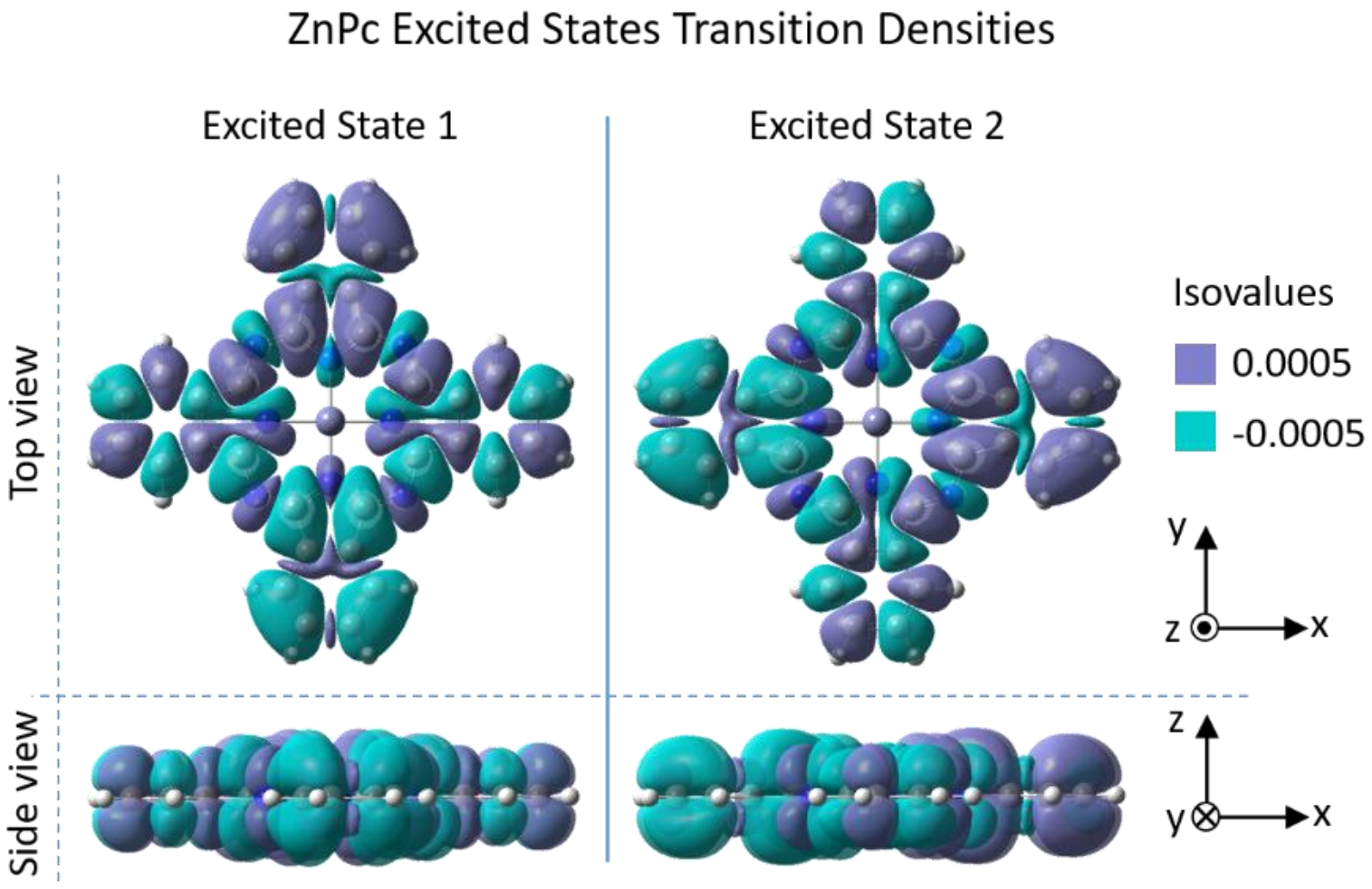

**Fig. S11 | Transition density of the two optically active lowest lying exited states for the ZnPc molecule**. Top views and side views are given.

## Heterodimers of PtPc–ZnPc molecules

We analyzed several inequivalent initial placements of the two molecules. When carrying out a full geometry optimization of the dimer, we found that the optimal distance between the metallic centers is 1.39 nm. We further stress that, for both the fully optimized geometries and the fixed distance geometries, several equilibrium configurations exist with comparable energies. Different intermolecular distances and relative orientations of the molecules are associated with slightly different properties. For the sake of brevity, we present here only a limited number of them. All the other results are available upon reasonable request.

A very relevant fact is the influence of the intermolecular interaction on the excited states of the molecules, which manifests via two main effects. i) In the excited states of the dimer, regardless of the intermolecular separation, it is still generally possible to recognize the two bright excited states of the PtPc and ZnPc molecule, even though the original twofold degeneracy of each state is lifted. ii) Due to the increased number of combinations of molecular orbitals available at low energy, we have found 8 excited states in the energy window up to 2.5 eV. In general, regardless of the intermolecular separation, among these low-energy excited states, at least four of them are optically active. Table 3 shows the values of the transition dipole matrix elements and oscillator strengths for the first ten excited states of a dimer in which all the degrees of freedom have been optimized. For this geometry, the distance between the metallic centers is 1.39 nm and hence the intermolecular interaction is maximized. We observe that the relevant excited states are the first 8, since excited states 9 and 10 have markedly higher energies which fall well outside the excitation capability of the laser. This fact is common to all the geometries of the heterodimer analyzed in this work (see also tables 4-8). In Fig.S12 we show the transition density for the first 8 excited states of the fully optimized heterodimer. While all of the states have a nonzero oscillator strength, we observe that the excited states 3, 4, 7, and 8 have a much higher value of the oscillator strength as compared to the others, which indicates that these 4 states are the most optically active. The shape of the transition density clearly allows us to identify states 3 and 4 as the states associated to ZnPc, whereas states 7 and 8 are associated to PtPc. Interestingly, state 3 and state 8 show a more delocalized transition density on the entire dimer. This allows to loosely identified them with the states whose energies were called $E_{dimer}$ and $E'_{dimer}$ in the main text. A similar delocalization was qualitatively observed for small separations ($\lesssim 1.6$ nm) of the molecules regardless of their relative orientation.

Table 3: PtPc–ZnPc dimer excited states for the fully optimized dimer as obtained by TD-DFT

| State | Energy (eV) | Wavelength (nm) | Transition dipole moment d(au) | | | Oscillator Strength |
|---|---|---|---|---|---|---|
| | | | $d_x$ | $d_y$ | $d_z$ | |
| 1 | 1.9645 | 631 | -0.3309 | 0.0654 | 0 | 0.0055 |
| 2 | 1.9718 | 629 | 0.2361 | -0.2442 | 0 | 0.0056 |
| 3 | 2.0359 | 609 | 3.2557 | -1.9009 | 0 | 0.7089 |
| 4 | 2.0433 | 607 | 0.6112 | 2.4341 | 0 | 0.3153 |
| 5 | 2.0607 | 602 | 0.4649 | -0.3392 | 0 | 0.0167 |
| 6 | 2.0697 | 599 | 0.1222 | -0.3048 | 0 | 0.0055 |
| 7 | 2.1511 | 576 | 2.0598 | 2.2677 | 0 | 0.4946 |
| 8 | 2.1583 | 574 | -1.7084 | 1.6090 | 0 | 0.2912 |
| 9 | 2.6597 | 466 | 0.0191 | 0.0147 | 0 | 0.0 |
| 10 | 2.7214 | 456 | -0.0036 | 0.0059 | 0 | 0.0 |

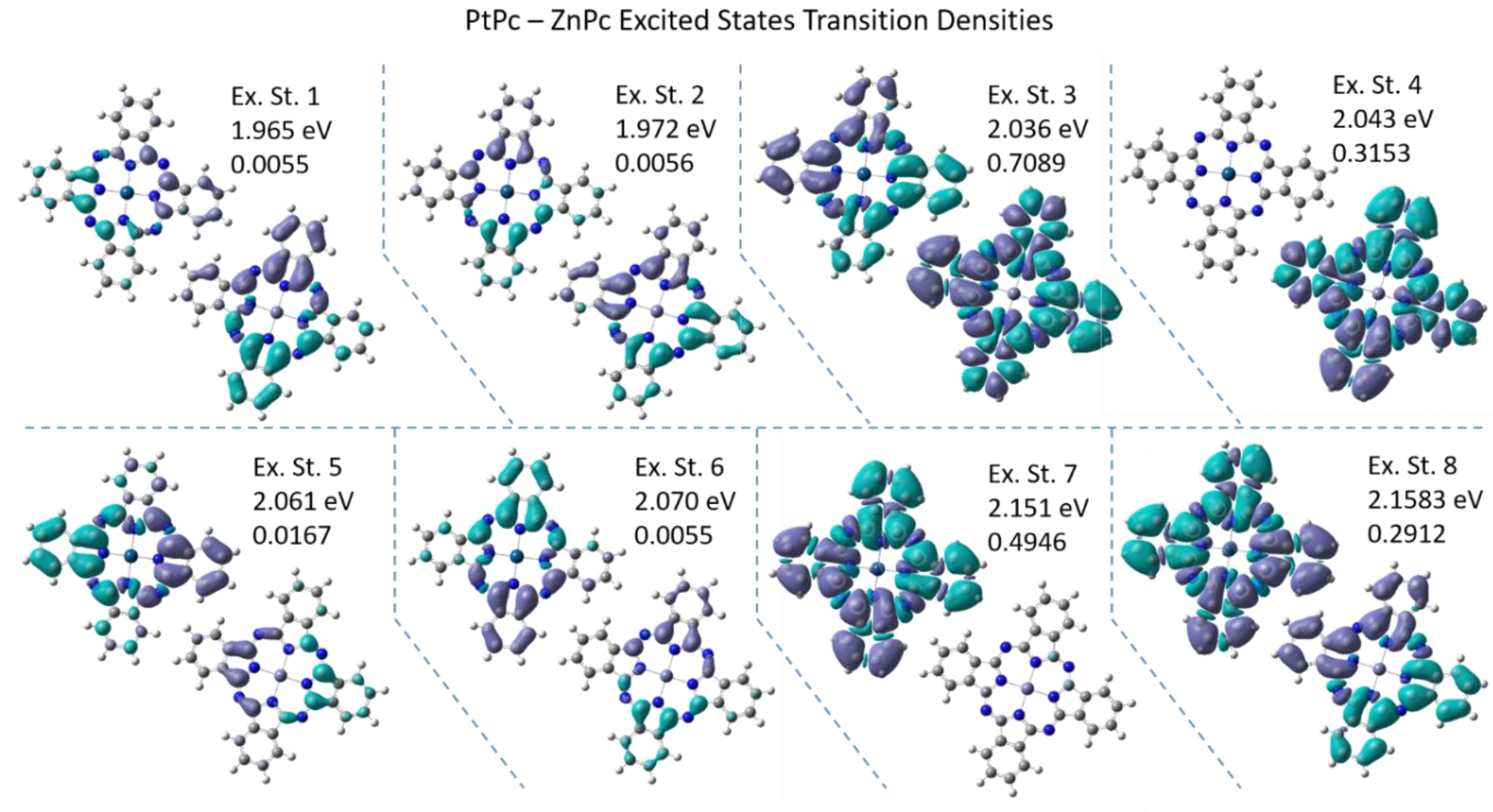

**Fig. S12 | Transition density of the 8 lowest lying exited states for the PtPc–ZnPc dimer**. Only top views are shown. All functions are even under reflection through the molecular plane, although they vanish on it.

In the experiments, the molecules in the heterodimer consistently adopted an approximate 45° relative orientation, with one of the PtPc “arms” positioned between two arms of the ZnPc. We analyze this specific configuration in detail below. Fig. S13 shows the optimized geometries at various fixed distances between the metal centers. For these geometries, we performed TD-DFT calculations to obtain the excited states along with their corresponding transition dipole moments and oscillator strengths. Tables 4–8 summarize the obtained results for the eight lowest-energy excited states, which fall within the relevant energy window. Given the energy separation of the optically active states, the absorption spectrum generally exhibits a two-peak structure, accompanied by possible satellites or fine-structure splitting, as discussed in the main text. As discussed above, it is possible to connect the double-peak structure with the two main excitations of the PtPc and ZnPc molecules. In Fig. S14 we plot the energy separation between these two peaks as a function of the intermolecular distance (the same data is reported as “oscillation period” in fs in the inset of fig.3b of the main text). Since in all cases we deal with eight excited stats, to compute the peak separation, the excited states are grouped into two sets (below and above 2.1 eV), and each peak position is determined as the oscillator-strength-weighted average energy within its respective group.

| Table 4: PtPc–ZnPc dimer excited states for d=1.4 nm | | | | | | |
| --- | --- | --- | --- | --- | --- | --- |
| State | Energy (eV) | Wavelength (nm) | Transition dipole moment d(au) | | | Oscillator Strength |
| | | | $d_x$ | $d_y$ | $d_z$ | |
| 1 | 1.9983 | 620 | -0.1005 | -0.6639 | 0. | 0.0221 |
| 2 | 2.009 | 617 | -0.2603 | -0.1867 | 0. | 0.005 |
| 3 | 2.0287 | 611 | 0.1292 | -1.1392 | 0. | 0.0653 |
| 4 | 2.0326 | 610 | 1.2552 | 1.6243 | 0. | 0.2098 |
| 5 | 2.0417 | 607 | -2.272 | -1.1273 | 0. | 0.3218 |
| 6 | 2.0429 | 607 | 0.3995 | -2.9025 | 0. | 0.4296 |
| 7 | 2.1539 | 576 | 2.6204 | -1.5325 | 0. | 0.4863 |
| 8 | 2.1572 | 575 | 1.4187 | 1.9287 | 0. | 0.303 |

Table 5: PtPc–ZnPc dimer excited states for d=1.6 nm

| State | Energy (eV) | Wavelength (nm) | Transition dipole moment d(au) | | | Oscillator Strength |
|---|---|---|---|---|---|---|
| | | | $d_x$ | $d_y$ | $d_z$ | |
| 1 | 2.0205 | 614 | 0.0114 | -0.2635 | 0. | 0.0034 |
| 2 | 2.0316 | 610 | 0.0807 | -0.0168 | 0. | 0.0003 |
| 3 | 2.0437 | 607 | 0.149 | -3.6386 | 0. | 0.664 |
| 4 | 2.0469 | 606 | -2.5982 | -0.2173 | 0. | 0.3409 |
| 5 | 2.0703 | 599 | -0.0613 | 0.0145 | 0. | 0.0002 |
| 6 | 2.072 | 598 | -0.0122 | -0.0775 | 0. | 0.0003 |
| 7 | 2.1555 | 575 | -0.1396 | 2.4874 | 0. | 0.3278 |
| 8 | 2.1558 | 575 | -2.9689 | -0.1154 | 0. | 0.4662 |

Table 6: PtPc–ZnPc dimer excited states for d=1.8 nm

| State | Energy (eV) | Wavelength (nm) | Transition dipole moment d(au) | | | Oscillator Strength |
|---|---|---|---|---|---|---|
| | | | $d_x$ | $d_y$ | $d_z$ | |
| 1 | 2.0356 | 609 | 0.0019 | 0.0418 | 0. | 0.0001 |
| 2 | 2.0433 | 607 | -0.0365 | -0.0059 | 0. | 0.0001 |
| 3 | 2.0464 | 606 | -0.0937 | -3.4151 | 0. | 0.5852 |
| 4 | 2.048 | 605 | 2.6992 | -0.1154 | 0. | 0.3662 |
| 5 | 2.1018 | 590 | -0.0018 | -0.0009 | 0. | 0. |
| 6 | 2.1026 | 590 | -0.0001 | 0.0033 | 0. | 0. |
| 7 | 2.1553 | 575 | -0.0324 | -2.6084 | 0. | 0.3593 |
| 8 | 2.1556 | 575 | 2.9394 | -0.0305 | 0. | 0.4563 |

Table 7: PtPc–ZnPc dimer excited states for d=2.0 nm

| State | Energy (eV) | Wavelength (nm) | Transition dipole moment d(au) | | | Oscillator Strength |
|---|---|---|---|---|---|---|
| | | | $d_x$ | $d_y$ | $d_z$ | |
| 1 | 2.0475 | 606 | -0.1178 | -3.2717 | 0. | 0.5376 |
| 2 | 2.0484 | 605 | 2.7589 | -0.1244 | 0. | 0.3828 |
| 3 | 2.0507 | 605 | -0.0015 | -0.0176 | 0. | 0. |
| 4 | 2.0561 | 603 | 0.0046 | 0.0002 | 0. | 0. |
| 5 | 2.1228 | 584 | -0.0011 | -0.0003 | 0. | 0. |
| 6 | 2.1232 | 584 | -0.0001 | 0.00132 | 0. | 0. |
| 7 | 2.1551 | 575 | -0.0712 | -2.6784 | 0. | 0.379 |
| 8 | 2.1553 | 575 | 2.9152 | -0.0718 | 0. | 0.449 |

Table 8: PtPc–ZnPc dimer excited states for d=2.2 nm

| State | Energy (eV) | Wavelength (nm) | Transition dipole moment d(au) | | | Oscillator Strength |
|---|---|---|---|---|---|---|
| | | | $d_x$ | $d_y$ | $d_z$ | |
| 1 | 2.048 | 605 | -0.0871 | -3.1818 | 0. | 0.5084 |
| 2 | 2.0485 | 605 | 2.8026 | -0.0929 | 0. | 0.3946 |
| 3 | 2.0636 | 601 | 0. | 0.0003 | 0. | 0. |
| 4 | 2.0675 | 600 | 0.0002 | 0. | 0. | 0. |
| 5 | 2.1386 | 580 | 0.0003 | 0. | 0. | 0. |
| 6 | 2.1389 | 580 | 0. | -0.0003 | 0. | 0. |
| 7 | 2.155 | 575 | 0.0163 | -2.7233 | 0. | 0.3916 |
| 8 | 2.1551 | 575 | -2.8978 | -0.0128 | 0. | 0.4434 |

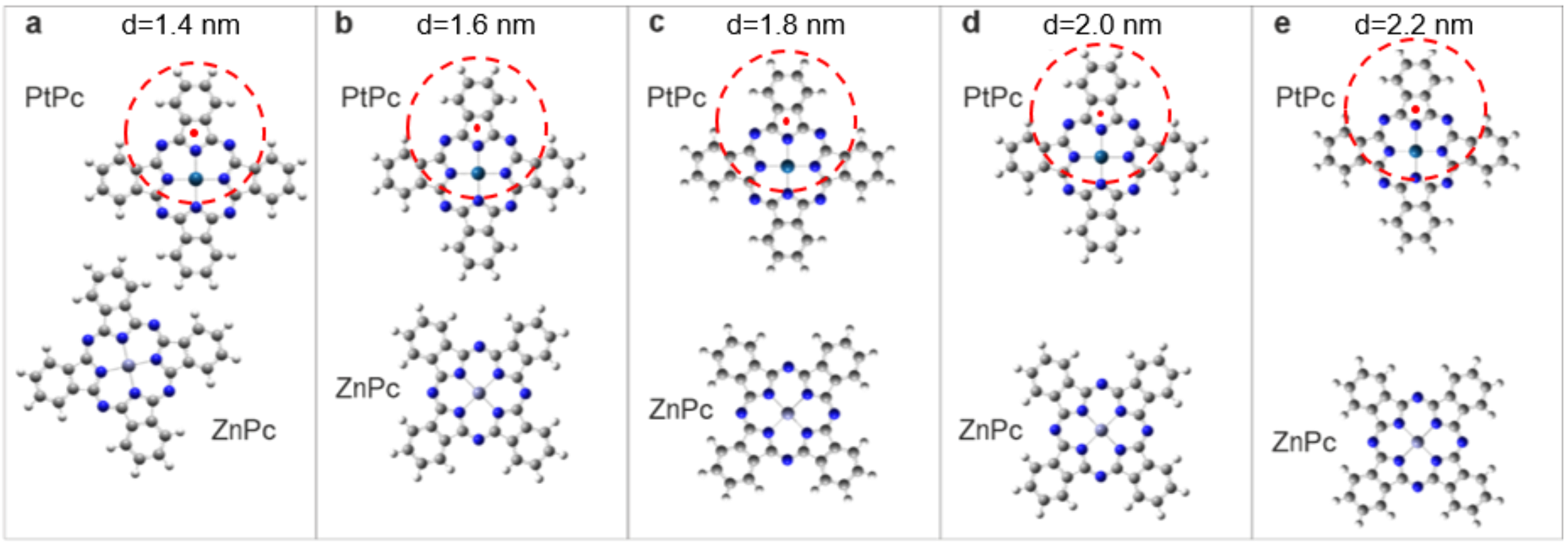

**Fig. S13 | Optimized dimer geometries as a function of the metal–metal distance for a 45° starting orientation of the phthalocyanines. a–e**, Optimized geometries for d = 1.4, 1.6, 1.8, 2.0 and 2.2 nm, respectively; these correspond to the results shown in Fig. 3d and Fig. S14. In each calculation, the distance $d$ between the metal centers was fixed and all other degrees of freedom were relaxed. The red dot and the red dashed circle mark the position of the STM tip and the integration region used to extract the simulated laser-induced STM current signal.

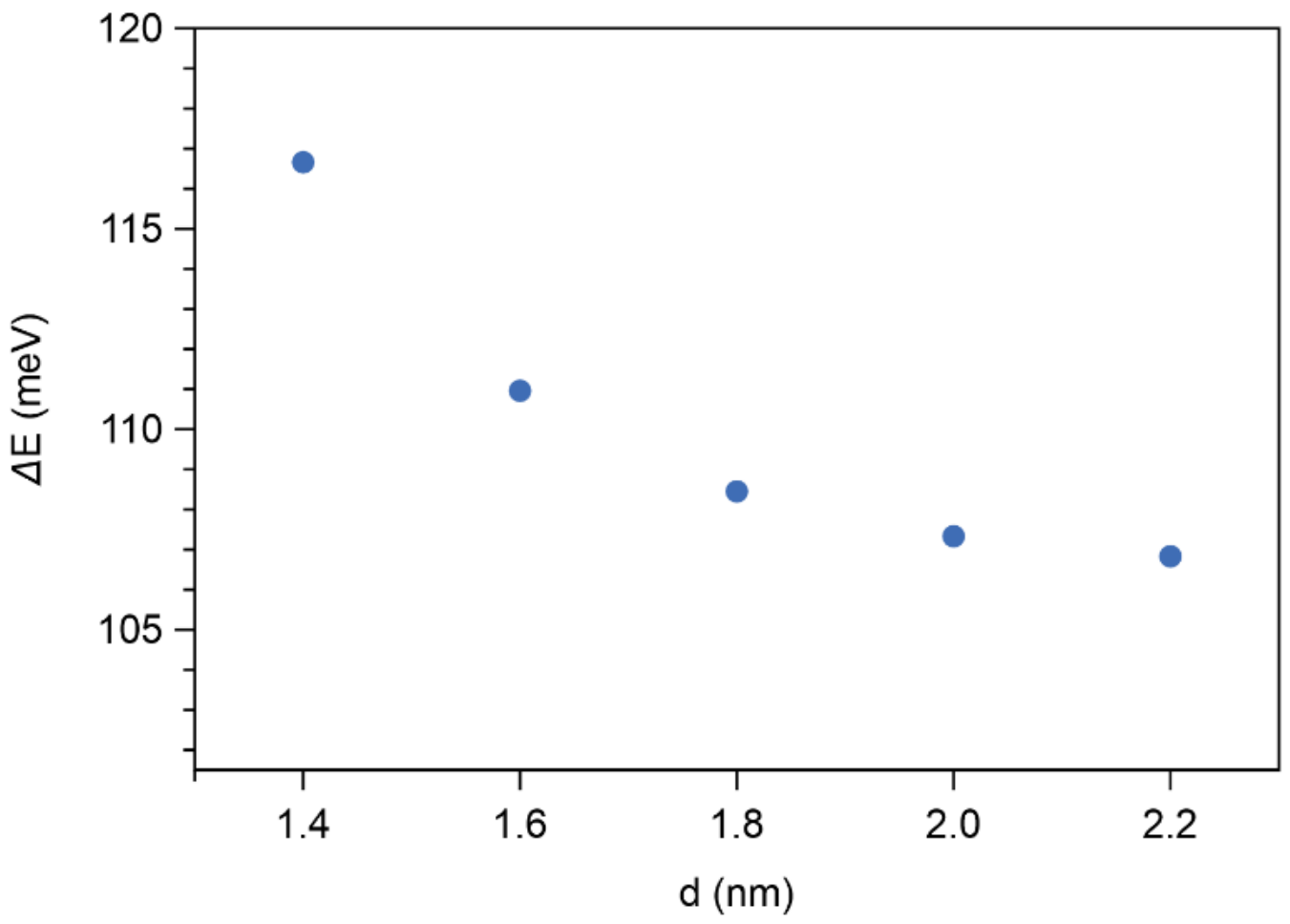

**Fig. S14 | Energy separation of the peaks**. Energy separation between the PtPc and the ZnPc peaks as function of the intermolecular distance.

The optical activity of each excited state in the STM cavity is significantly influenced by the positioning of the STM tip. This effect is described by modelling the near field due to the tip by a two point-dipole with one dipole at the tip position and another one at the image position in the metallic surface. More details on the calculation are given in our previous work [10], where we applied this model on copper naphthalocyanine. In this approximation the two free parameters are the vertical positions of the dipoles in the tip and in the surface with respect to the molecular plane. We adopted $z_{Tip} = 11$ au (au atomic units) and $z_{Surfae} = -56$ au; the latter value is consistent with having a 3-layer-thick NaCl layer on top of the metal surface.

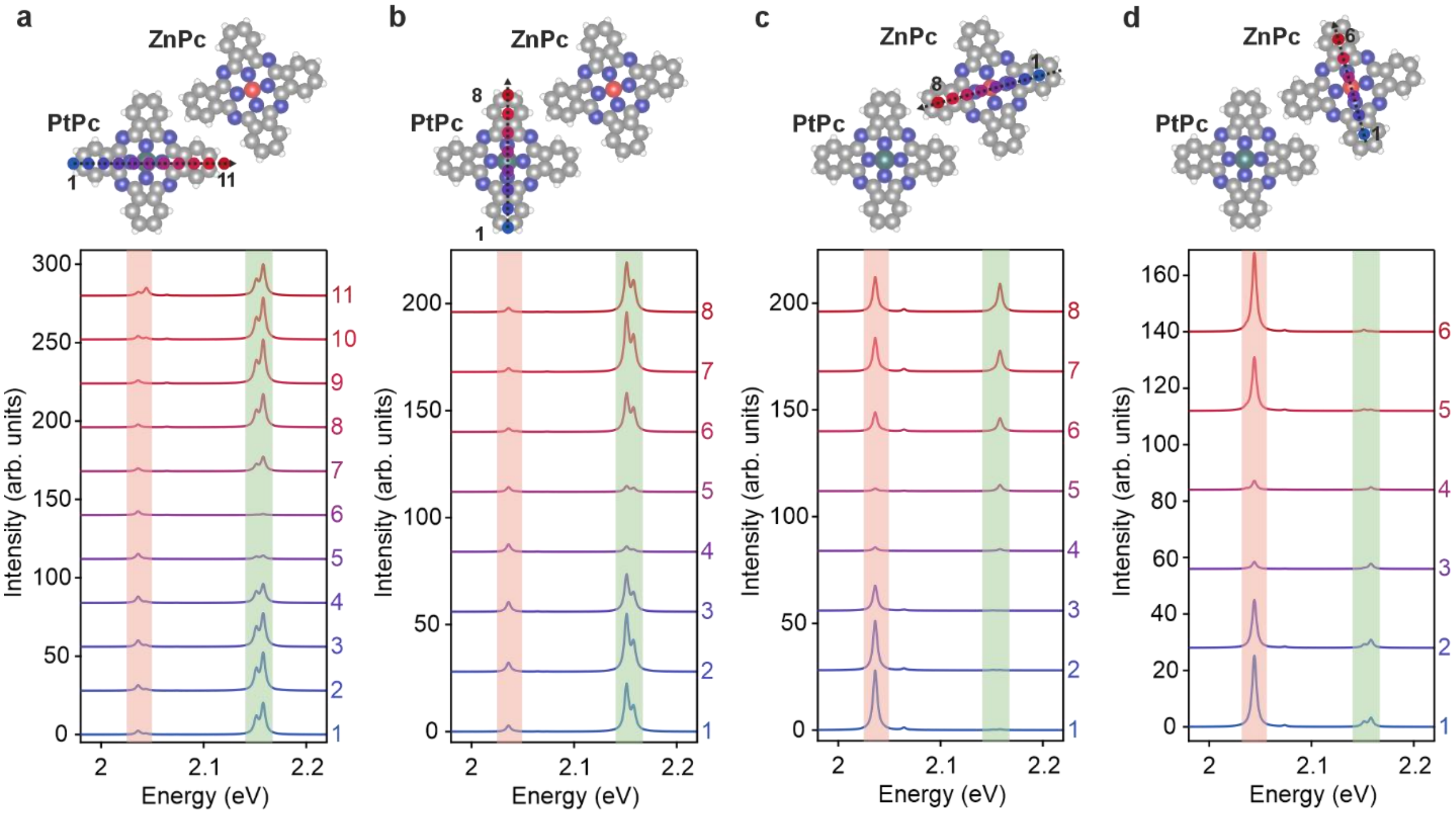

**Fig. S15 | Simulated local spectra of a fully optimized PtPc–ZnPc dimer at an intermolecular separation of 1.39 nm. a, b,** Spectra calculated at 11 and 8 different positions, respectively, along two paths across the PtPc molecule. **c, d,** Corresponding spectra calculated at 8 and 6 different positions along two paths across the ZnPc molecule. The upper schematics indicate the sampling positions with colored markers; the Pt and Zn centres are shown in green and red, respectively. The colors and numbers of the spectra in the lower panels match the positions indicated above. Spectra are vertically offset for clarity, and intensities are given in arbitrary units. The higher-energy feature near 2.15–2.16 eV is generally most prominent over PtPc, whereas the lower-energy feature near 2.04 eV dominates at most positions over ZnPc. Furthermore, the multiple structure of both peaks becomes evident with the components having different intensity depending on the tip position.

## Time-dependent Schrödinger equation (TDSE) simulations

Using the excited state energies and transition dipole moments (tables 4-8) we study the time evolution of the state of the system in the presence of the two laser pulses, by solving the time dependent Schrödinger equation (we use atomic units unless otherwise stated):

$$i \frac{\partial}{\partial t} |\Psi(t)\rangle = \left(H_0 + W(t)\right)|\Psi(t)\rangle, \tag{1}$$

where the many-body state is expanded in a basis of eigenstates $|\psi_m\rangle$ of the field-free Hamiltonian $H_0$ with eigenenergies $\varepsilon_m$, and m ranges from 0 (the ground state) to 8, as only the first 8 excited states are populated by the laser frequency. The time-dependent perturbation is written as $W(t) =$ $W_{km}(t) = -\boldsymbol{\mu}_{km} \cdot \boldsymbol{E}(t)$, with $\boldsymbol{\mu}_{km}$ the transition dipole matrix element between states *k* and *m*, and $\boldsymbol{E}$(t) the time dependent electric field, which for two laser pulses with a $\tau$ delay takes the form:

$$\boldsymbol{E}(t) = \boldsymbol{\epsilon} E_0 \left[ G(t) sin(\omega t) + G(t-\tau) sin\big(\omega(t-\tau)\big) \right]. \tag{2}$$

In eq.2 $\boldsymbol{\epsilon}$ is the polarization of the light, $E_0$ is the amplitude of the electric field, $\omega$ is the central frequency of the laser pulse, and $G(t)$ is the laser pulse envelope, which is assumed to be a Gaussian function with full width at half maximum $W$, $G(t) = 2\sqrt{\frac{\ln(2)}{\pi}} \exp\left[-4\, ln(2) \frac{(t-W)^2}{W^2}\right]$. Notice that we are using identical laser pulses, as it is done in the experiment.

Using the expansion $|\Psi(t)\rangle = \sum_{m=0}^{8} c_m(t) |\psi_m\rangle$ in the interaction picture, where $c_m(t) = b_m(t) e^{-i\, \varepsilon_m t}$, eq.(1) is recast in a system of first-order coupled differential equations for the $b(t)$ coeifficients,

$$i\, \dot{b}_k(t) = -\sum_m \boldsymbol{\mu}_{km} \cdot \boldsymbol{\epsilon}\, E_0 \left[ G(t) sin(\omega t) + G(t-\tau) sin\big(\omega(t-\tau)\big) \right] e^{i\, \omega_{km} t} b_m(t) \tag{3}$$

where $\omega_{km} = \varepsilon_k - \varepsilon_m$. Further simplification in eq.(3) is obtained setting to 0 the transition dipole matrix elements between two excited states ($\boldsymbol{\mu}_{km} = 0$ when both $k > 0$ and $m > 0$). This assumption is justified by the fact that the laser light does not couple the excited states as the incident light frequency is much higher than the energy separation between the excited states (we recall that the experimental bandwidth of the laser is $\sim 1.8 - 2.1$ eV, whereas the maximum excited-to-excited energy difference in the TDDFT frequency is $\lesssim 0.15$ eV). We also assume that the light does not couple the states with themselves, which is to say $\boldsymbol{\mu}_{kk} = 0$. Eq.(3) is solved numerically for values of $\tau$ as a parameter comprised in the investigated pump-probe delay. The resulting $b_m(t)$ coefficients thus depend on the chosen value of τ, so that from now we will explicitly indicate this dependence and will use the notation $b_k(t, \tau)$.

Using these coefficients, we can reconstruct the time dependent many body $\Psi(t)$ state. Evaluating the expectation value of the density operator $\hat{\rho}(\boldsymbol{r}) = \sum_{j}^{N_{electrons}} \delta(\boldsymbol{r} - \boldsymbol{r}_j)$ on this state gives access to the time- and delay-dependent density:

$$\begin{aligned} \rho(\boldsymbol{r}, t, \tau) = {} & |b_0(t,\tau)|^2\, \rho_0(\boldsymbol{r}) + \sum_{m=1}^{8} |b_m(t,\tau)|^2\, \rho_m(\boldsymbol{r}) + \\ & 2Re\left[ \sum_{m=1}^{8} b_0^*(t,\tau) b_m(t,\tau)\, e^{-i\varepsilon_m t} \rho_{0m}(\boldsymbol{r}) \right] + \\ & 2Re\left[ \sum_{m=1}^{8} \sum_{k>m}^{8} b_m^*(t,\tau)\, b_k(t,\tau)\, e^{i\omega_{km} t} \rho_{mk}(\boldsymbol{r}) \right] \end{aligned} \tag{4}$$

where $\rho_m$ is the density of the *m* state and $\rho_{mk}$ is the transition density between the *m* and *k* state. In the weak field regime, as it is the case in the present experiment, we have $b_0 \approx 1$ and $b_m \approx 0$ so eq.(4) is dominated by the first term. Therefore, to highlight the coherence induced by the light pulses, we follow the common practice and define the charge density variation with respect to the ground state:

$$\Delta\rho(\boldsymbol{r}, t, \tau) = \rho(\boldsymbol{r}, t, \tau) - \rho_0(\boldsymbol{r}) =$$

$$\sum_{m=1}^{8} |b_m(t,\tau)|^2 \left(\rho_m(\boldsymbol{r}) - \rho_0(\boldsymbol{r})\right) + 2Re\left[\sum_{m=1}^{8} b_0^*(t,\tau) b_m(t,\tau)\, e^{-i\varepsilon_m t} \rho_{0m}(\boldsymbol{r})\right]$$

$$+\, 2Re\left[\sum_{m=1}^{8} \sum_{k>m}^{8} b_m^*(t,\tau)\, b_k(t,\tau)\, e^{i\omega_{km} t} \rho_{mk}(\boldsymbol{r})\right] \qquad (5)$$

We emphasize that $\Delta\rho$ is a measurable quantity. In the present experiment it is directly connected to the variation of the measured current intensity at the STM tip, which is a functional of the density, $\Delta I_{STM}(\boldsymbol{r}, t, \tau) = \mathcal{F}(\Delta\rho(\boldsymbol{r}, t, \tau))$ where $\mathcal{F}$ describes the transmission and all other tip specific properties. A detailed modelling of $\mathcal{F}$ goes beyond the scope of this work. Here the local collection of current by the STM tip has been qualitatively modelled by integrating the charge density variation $\Delta\rho$ in a limited portion of the space near the tip position.

We have computed $\Delta\rho$ for the geometries shown in Fig.S13 using the following settings. The central frequency of the pulse was $\omega = 2.1$ eV (this value lies in the middle of the excited states of the heterodimer), the duration $W = 20$ fs and the peak electric field $E_0 = 1 \times 10^{-4}$ au. The chosen value of the electric field ensures that we are fully in the weak field regime. This is confirmed by the fact that $|b_0|^2 \geq 0.9$ in all considered cases. Eq.(3) was numerically solved for $\tau \in [0,1100]$fs, with steps $\delta\tau = 0.05$fs, in a time window $t \in [0, t_f]$ and an adaptive time step. We used $t_f = \tau_{max} + 7W = 1240\ \text{fs} = 51263.3$ au, which ensures that all the dynamics is finished for all values of $\tau$. We used $t_f$ as the observation time in evaluating $\Delta\rho$. We have used two in-plane polarization vectors, one along the line connecting the metallic centers and the other perpendicular to it. For each polarization, $\Delta\rho$ has been integrated in a cylindrical region perpendicular to the molecular plane, with the axis of the cylinder passing through the centroid of the pyrrole ring of the PtPc molecule, which lies the farthest away from the ZnPc. The radius of the cylinder was 10 atomic units, and the out of plane integration region extrema where $[0, \infty]$, where 0 is the molecular plane (see the dot and the dashed circle in Fig.S13). Several other settings have been tested for the integration region, giving qualitatively equivalent results when physically similar condition were set. The results of these tests are omitted for brevity and are available upon reasonable request. The final “theoretical signal” is obtained averaging over the two polarization direction and is reported in Fig.S16 for the five different distances between the metallic centers analyzed in this work (cf. Fig.S13). To take into account the loss of signal due to decoherence induced by vibrations and the coupling with the substrate, we have added a phenomenological non-Hermitian term to the unperturbed Hamiltonian $H_0$ . This is equivalent to adding an exponential decaying term to the coefficients, which become $c_m(t) = b_m(t) e^{-i\,\varepsilon_m t - \frac{t}{T_m}}$, where $T_m$ is the lifetime of the m-th excited state. We adopted a single lifetime $T_m = T = 600$ fs for all the excited states, using a value that stands in between the experimentally measured decoherence time of the excited states of PtPc and ZnPc (cf. Fig. S2).

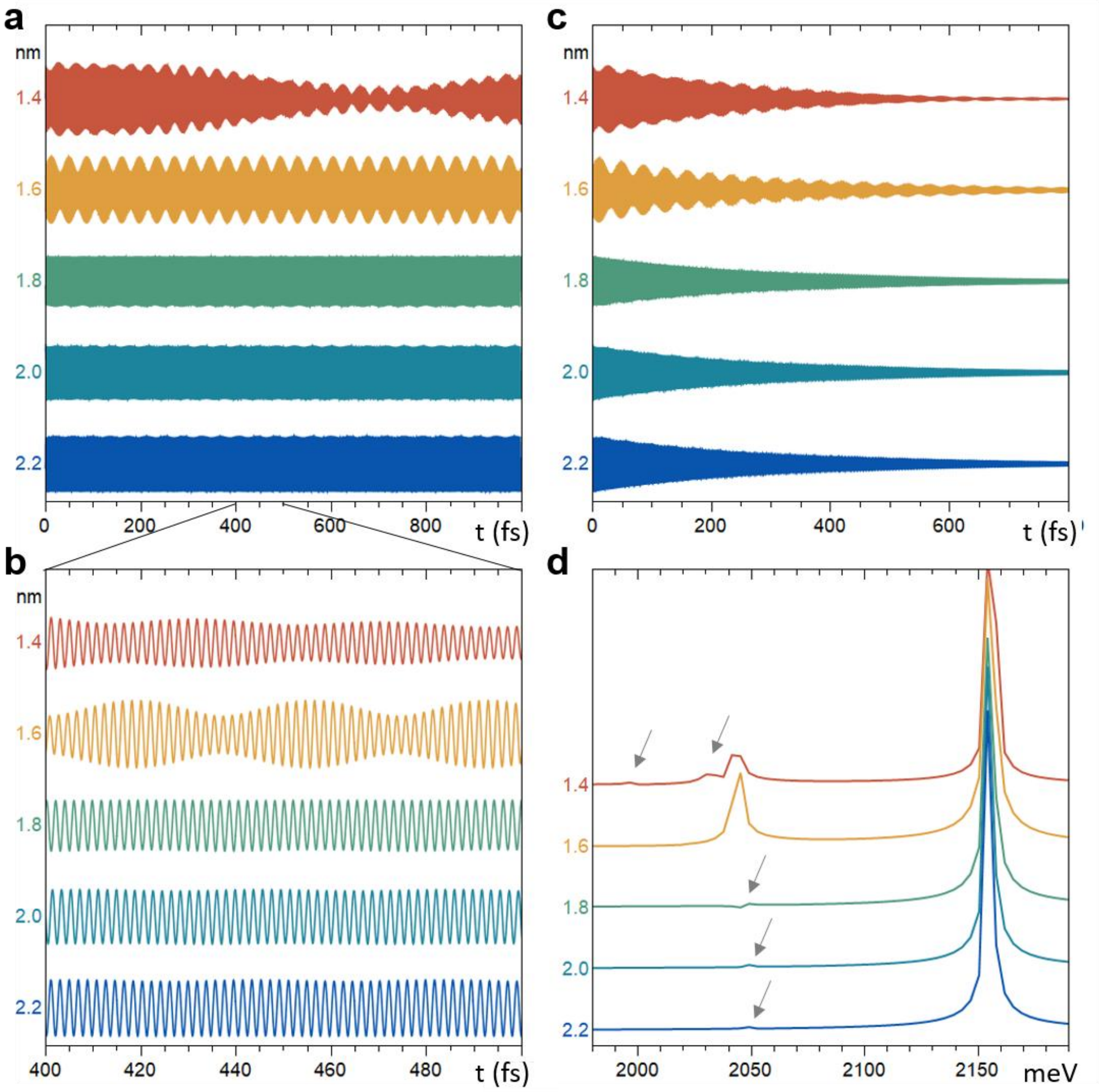

**Fig. S16 | Computed $\Delta\rho$ of the PtPc-ZnPc dimer by TDSE. a, b** Simulated laser-induced STM current for the PtPc-ZnPc dimer, collected by placing the tip over the PtPc pyrrole ring opposite the ZnPc molecule (see Fig. S13). From top to bottom, the distance $d$ between the metallic centers increases from 1.4 nm to 2.2 nm and is annotated on the vertical axis. All traces exhibit a fast beating (better seen in panel **b**, $\sim 0.5$ PHz, $\sim 2$ fs) arising from coherent oscillations between the ground and the excited states. For $d \leq 1.6$ nm a slow beating ($\sim 30$ THz, $\sim 35$ fs) is clearly visible; this signal, due to coherent oscillations between the PtPc and ZnPc excited states, is also present at larger $d$ but with a dramatically reduced intensity. At $d = 1.4$ nm a very slow beating ($\sim 1$ THz, $\sim 1$ ps) is also observed, originating from the beating between the split peaks around $\sim 2050$ meV and the two components of the double peak at $\sim 2150$ meV (see panel **d**). A similar

modulation is present also in the experimental data for the strong interacting molecules (cf. Fig.4 b, c of the main text). **c,** Simulated current including decoherence (see the text for details). The curves plotted in Fig. 2j, k of the main text are obtained by mirroring these traces across $\tau = 0$, which is valid since the two laser pulses are identical. **d,** Fast Fourier Transform of the data in panel **a** within the energy range 1980-2190 meV (the spectra are displaced for clarity). In all cases, the $\sim 2.150$ meV peak is present, which is primarily associated with the PtPc molecule and responsible for the fast beatings. As the intermolecular distance decreases, this peak slightly shifts at higher energies and broadens reproducing the trend of the TD-DFT simulated spectra (cf. fig.3d of the main text). The lower-energy peak at $\sim 2050$ meV (associated with ZnPc) is clearly visible only for $d \leq 1.6$ nm, while at larger intermolecular distances it becomes barely discernible on this scale. At $d = 1.4$ nm this low-energy peak splits into at least three components.

## Theoretically reconstructed excitonic wavepacket motion

In order to analyze the coherent evolution of the excitonic wavepacket launched by the first laser pulse and probed by the second pulse, we have solved eq.1 for a single pulse electric field, namely $\boldsymbol{E}(t) = \boldsymbol{\epsilon} E_0 \, [G(t) sin(\omega t)]$ and retrieved the time-dependent state:

$$|\overline{\Psi}(t)\rangle \propto \sum_{m=1}^{8} c_m(t) \, |\psi_m\rangle = \sum_{m=1}^{8} b_m(t) \, e^{-i \, \varepsilon_m t} \, |\psi_m\rangle \tag{6}$$

where the $\propto$ sign stems from the fact that in $|\overline{\Psi}\rangle$ we are not considering the ground state part (whereas including the decoherence term is straightforward, as discussed above). We can construct the reduced density in real space as done before (notice that in eq.(6) the terms related to the ground states are missing; these terms would give rise to either time independent terms or to fast oscillating terms):

$$\bar{\rho}(\boldsymbol{r}, t) = \sum_{m=1}^{8} |b_m(t)|^2 \, \rho_m(\boldsymbol{r}) + \sum_{m=1}^{8} \sum_{k=1}^{8} b_m^*(t) b_k(t) e^{i \, \omega_{km} t} \rho_{mk}(\boldsymbol{r}) \tag{7}$$

In eq.(7), the first term represents the time evolution of the “population” of the excited states. It is worth mentioning that the coefficients $b_m(t)$ are constant when there is no perturbation so that the populations are constant when the laser pulse is over. The second term in eq.(7) represents the “coherences” between the excited states and shows a time evolution, even in absence of perturbation. This time modulation is responsible for the slow quantum beating observed in the experiment. As done for the experimental wave packet, we can reconstruct the spatial variation of the coherence term including all the excited states involved in the dynamics. This is done by computing:

$$\bar{\rho}_{coh}(\boldsymbol{r}, t) = \sum_{m=1}^{8} \sum_{k=1}^{8} b_m^*(t) b_k(t) e^{i \, \omega_{km} t} \rho_{mk}(\boldsymbol{r}) = \sum_{m=1}^{8} \sum_{k>m}^{8} 2Re[c_m^*(t) c_k(t)] \rho_{mk}(\boldsymbol{r}) \tag{8}$$

And the result is shown in Fig. S17.

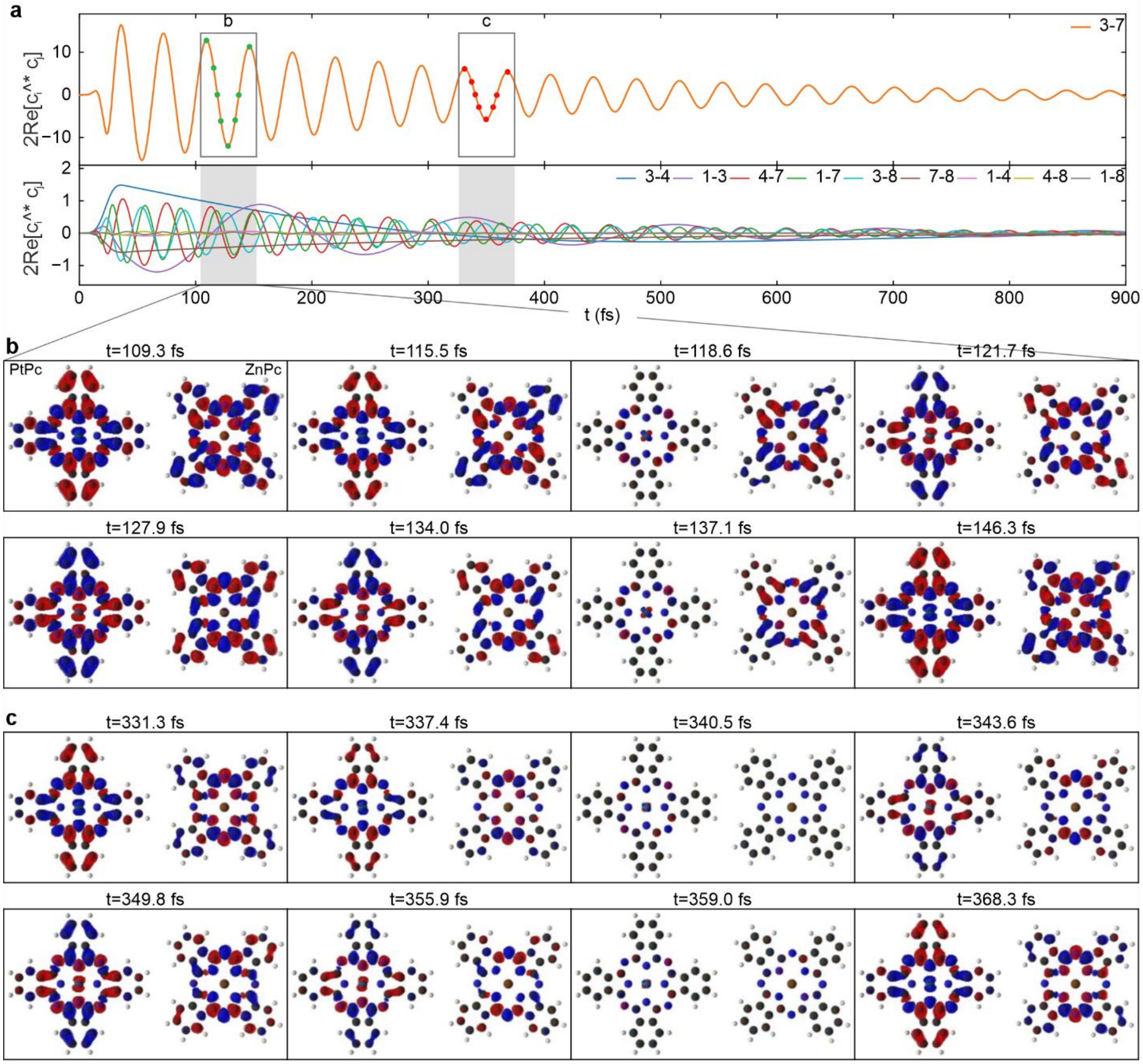

**Fig. S17 | Theoretically reconstructed excitonic wavepacket motion.** Temporal evolution of the quantum coherence terms between the excited states of the PtPc-ZnPc dimer for d=1.6nm molecules calculated by TDSE including a single laser pulse polarized with $W = 20$ fs and polarized along the line connecting the metal centers (x-axis); the maximum of the laser pulse arrives at $t = W = 20$ fs; a decoherence term $e^{-t/T}$ with $T = 600$ fs is included from $t = 0$. **a**, The dominant term, i.e., between the states #3 and #7 is shown in the top panel, while other terms are shown in the bottom panel (3-4,…1-8). **b,** Snapshots of the excitonic wavepacket motion at several instants of time as indicated by the light-green dots in **a** (top-panel). The wavepacket motion was calculated by considering the coherence contributions from all the excited electronic states. **c,** Snapshots of the excitonic wavepacket motion at several instants of time as indicated by the red dots **a** (top-panel)**.** The instants of time are also annotated on top of each panel. Red and blue isosurfaces correspond to the density of $\rho = +1 \times 10^{-5}$ and $-1 \times 10^{-5}$ (arbitrary units),

respectively. The wavepacket flips its direction of motion every half-period of the coherent energy transfer. In each panel, the PtPc molecule is on the left, whereas the ZnPc molecule is on the right. The excitonic wavepacket motion is overlaid on top of the ball-stick model of the molecules.

## Evaluation of the real space functions in $\boldsymbol{\Delta\rho}$

The evaluation of charge density difference $\Delta\rho$ as space dependent function (cfr. in eq.(5)) requires the evaluation of: i) the charge density difference between the ground and the n-th excited state: $(\rho_n(\boldsymbol{r}) - \rho_0(\boldsymbol{r}))$; ii) the transition density between the ground and the n-th excited state $\rho_{n0}(\boldsymbol{r})$; iii) and the excited-to-excited transition density $\rho_{mn}(\boldsymbol{r})$. The excited-to-excited transition densities enter also in the evaluation of the coherence reduced density matrix (eq.(8)).

For i) and ii), the TD-DFT formalism offers a way of expressing those quantities as function of the one electron molecular orbitals, with the expansion coefficients being the output of the TD-DFT computation. The charge density differences and the ground-to-excited transition densities have been computed on a spatial grid using the freely available post-processing tool Multiwfn [7].

The excited-to-excited transition density, on the other hand, are not easily obtained from the standard TD-DFT calculation. It is however possible to obtain a relatively good qualitative approximation for these functions constructing the state-to-state transition density matrices in the Tamm-Dancoff approximation using the linear response TD-DFT excitation vectors [11]. In practice, we suppose that each excited state can be written, starting from the many body ground state, as a linear combination of one electron excitations, thus involving an “electron promotion” from a filled (in the ground state) molecular orbital to an empty one. Then, using the molecular orbitals’ functional forms, the excited-to-excited transition density is written as:

$$\rho_{mn}(\boldsymbol{r}) = \sum_{a,b} D_{\alpha,\beta}^{m \to n} \phi_\alpha(\boldsymbol{r}) \phi_\beta + \sum_{i,j} D_{i,j}^{m \to n} \phi_i(\boldsymbol{r}) \phi_j \tag{9}$$

Here $\phi$ are molecular orbitals and we use Greek indices to indicate the filled molecular orbitals in the ground state whereas Latin indices indicate empty molecular orbitals in the ground state. The expansion coefficients in eq.(9) are given by:

$$D_{\alpha,\beta}^{m \to n} = \sum_i X_{i\alpha}^m X_{i\beta}^n \quad \text{and} \quad D_{i,j}^{m \to n} = -\sum_\alpha X_{i\alpha}^m X_{j\alpha}^n$$

Where the $X_{i\alpha}^m$ is the coefficient corresponding to the excitation of an electron from $\phi_\alpha$ to the $\phi_i$ orbital, in the m-th excited state expansion computed via TD-DFT.